\pdfoutput=1
\documentclass[11pt]{article}

\usepackage{rsreport}

\begin{document}

\makereporttitle
  {RSInfer: Rethinking Inference Infrastructure When AI Agents Become the Systems Engineers}
  {Transactional Hot-Reloading and Autonomous Optimization of Live GPU Inference Stacks}
  {Tianyuan~Wu$^{1}$, Wei~Gao$^{1}$, Ruibo~Fan$^{2}$, Chaokun~Chang$^{1}$, Hanfeng~Lu$^{1}$, Yuechen~Tao$^{2}$, Yinghao~Yu$^{2}$, Wei~Wang$^{1}$}
  {$^{1}$HKUST \quad $^{2}$Alibaba Group \quad$\cdot$\quad \href{https://github.com/open-agent-infra/RSInfer}{\texttt{open-agent-infra/RSInfer}}}

\begin{abstract}

In agent-driven \emph{Recursive Self-Improvement (RSI)}, coding agents iteratively
probe, rewrite, and benchmark schedulers, caches, and GPU kernels on a live LLM
serving engine every few minutes. Existing engines (vLLM, SGLang, DeepInfer)
bind mutable code to context-bound GPU weights, memory pools, communicators, and CUDA
graphs, forcing 1--15.5\,min restarts across 1--4 GPUs, while in-place patching
and host dynamic updaters silently replay stale graphs, deadlock lockstep
collectives, or mask bugs behind residual warm state.
        
We present \rsinfer{}, an LLM serving engine re-architected for fast, safe, and
accountable RSI. \rsinfer{} keeps early GPU
binding on the data plane while turning state ownership, bindings, and
identity into statically checked control-plane contracts. A
stable, domain-agnostic microkernel decouples resident \emph{state units} from
stateless \emph{logic units} so all serving code reloads in place in seconds
(\emph{fast}); typed
GPU bindings (\emph{live}, \emph{by-address}, \emph{by-value}) drive minimal
rebuilds under a TLA+-checked epoch-aligned multi-rank transaction
(\emph{safe}); and canonical state identities pair residue-free reverts with
asynchronous cold-start verification (\emph{accountable}).
        
\rsinfer{} commits 1-GPU code and configuration edits in 1.00--2.22\,s
($32\times$--$99\times$ faster than warm vLLM/SGLang restarts) and 4-GPU graph
reloads in a 5.18\,s median. Across 4--12\,h autonomous campaigns on three
27B--1.0T models (1--4~GPUs), it blocks 12 silent-corrupting kernels, reverts
regressions with zero HBM residue, and catches a warm-masked cold-start bug. All
three evolved engines outperform SGLang and prefix-cached DeepInfer, reaching
19.0\%--31.8\% higher output throughput on unseen 256K AgentX traces and
$1.74\times$ higher peak throughput on colocated 1.0T MoE traffic.
\rsinfer{} is open-sourced at \url{https://github.com/open-agent-infra/RSInfer}.

\end{abstract}

\section{Introduction}
\label{sec:intro}

Manually tuning an LLM serving stack for each deployment no longer scales. Every
deployment demands optimizations tailored to its model and SLOs, yet models now
combine hybrid attention, sparse expert layers, and low-precision
formats~\cite{yang2025gated,deepseek2024v3,nvidia2025nvfp4}, while workloads
prioritize either interactive latency or batch throughput. Worse, neither
dimension stays fixed: new model families arrive every few weeks and production
traffic drifts. To keep pace, coding agents step in as autonomous systems
engineers: they profile live bottlenecks, synthesize custom GPU
kernels~\cite{ouyang2025kernelbench,lange2025aicuda}, and
co-design caches and schedulers in a closed loop~\cite{seis2026}. We call this
workflow \emph{Recursive Self-Improvement (RSI)}~\cite{kimi2025k2,seis2026}, in
which an external coding agent iteratively modifies, applies, and evaluates a
live serving engine to improve its performance. Unlike human release cycles that
ship infrequent, vetted updates, agent-driven RSI iterates by trial and
error---issuing dozens of unreviewed, cross-layer probes and code edits every
hour.

Closed-loop RSI~\cite{seis2026,deng2026infradev} hence requires updates that
apply in seconds, never corrupt execution silently, and remain
\emph{accountable}, so every measurement reflects only the active code and any
trial reverts cleanly. Production serving engines such as
vLLM~\cite{kwon2023vllm}, SGLang~\cite{zheng2024sglang}, and
DeepInfer~\cite{deepinfer2026} cannot meet these requirements by design
(\S\ref{sec:background}), exposing three structural faults. First, shared worker
lifetimes force a full engine restart on any code edit. Modules that re-import
in milliseconds share a worker process with GPU weights, memory pools,
communicators, and CUDA graphs, preventing isolated reloads and costing
64--104\,s in SGLang and vLLM on one SM100 GPU even from host RAM without CUDA
graphs (Figure~\ref{fig:eval_overhead}). Second, patching a live worker in place fails
silently. Captured CUDA graphs freeze device addresses and kernel code without
replay checks, so after we unloaded a module or freed a buffer on a GPU, live
graphs replayed stale code or read freed memory with zero CUDA errors
(Table~\ref{tab:gpu_failure_modes}, \S\ref{sec:bg_failures}). Third, repeated patches accumulate residual state
across trials: uncleaned graph reloads leak GPU memory, while state left by
earlier runs can mask bugs in a new patch until a fresh restart
(\S\ref{sec:lessons}). Evaluating a patch on the live worker thus measures
accumulated patch history rather than the active code alone, and unversioned
engine state prevents clean revert. All three faults share one architectural
cause: because component state ownership and GPU bindings remain
implicit, an update must either rebuild everything or risk stale,
history-dependent state.

No existing solution addresses all three faults. LLM serving hooks touch
tensors, not code: by design, weight-refit APIs and
\code{sleep}/\code{wake} modes only overwrite or offload values at fixed shapes.
Component microreboots~\cite{candea2004microreboot} restart processes cheaply by
externalizing state, but a GPU worker respawned via \code{fork()} or paired with
a CUDA IPC weight daemon still loses the communicators, virtual-memory pools,
NVLink symmetric memory, and captured CUDA graphs bound to its CUDA context
(\S\ref{sec:background}). Dynamic software updating, from OS kernel and C
updaters~\cite{arnold2009ksplice,hayden2012kitsune} to managed
runtimes~\cite{armstrong2007erlang,cordis2024}, avoids restarts by redirecting
code references and migrating state in host memory at a quiescent point. GPU
serving instead relies on \emph{early hardware binding} for speed: captured CUDA
graphs freeze kernel and address references on the device so steps replay
without host dispatch. Because these bindings and device memory pools sit beyond
a host updater's reach, in-place patches still fail silently and leave residual
state. Host updaters also patch one process at a time, yet GPU workers run
lockstep per-layer collectives, so switching or rolling ranks back at different
steps can corrupt or hang execution.

In this technical report, we present \rsinfer{}, an LLM serving engine re-architected for
\emph{fast}, \emph{safe}, and \emph{accountable} RSI. Our key insight is that
the three faults stem not from early hardware binding itself, but from leaving
state ownership and hardware bindings implicit. \rsinfer{} therefore keeps early
binding on the data plane and makes ownership and bindings explicit to the
control plane. Every component declares the GPU state it owns and how its
dependencies bind to hardware, so on each edit the control plane derives which
state stays live and which captured graphs to rebuild. Retrofitting such
declarations onto an existing serving engine is unsound: monolithic workers interleave
state, imports, and graph captures across modules (\S\ref{sec:background}),
where any missed dependency reintroduces residual state or silent stale replay.
We instead isolate serving logic and state into encapsulated units, mediate
cross-unit access through tracked runtime contexts, and statically reject
module-level globals, cross-unit imports, and undeclared graph captures before
any edit applies (\S\ref{sec:overview}--\S\ref{sec:mechanisms}). On this foundation, \rsinfer{} makes
updates fast, safe, and accountable through three mechanisms.

First, explicit state ownership makes updates fast by decoupling code and state
lifetimes (Figure~\ref{fig:arch_map}). \rsinfer{} divides its units by lifetime:
\emph{state units} own GPU weights, memory pools, and communicators, whereas
\emph{logic units} implement models, kernels, schedulers, and graph compilers
and hold no state across reloads (\S\ref{sec:design_units}). An edit reloads only
the affected logic units. State units stay live in the same process and CUDA
context, and the hot path replays captured graphs directly against them after
one $O(1)$ staleness check. All serving-stack components reside in
hot-reloadable units that update in place within seconds, atop a stable,
domain-agnostic microkernel of about 10k lines of Python that manages unit
lifecycles, inter-process streams, and update transactions with no notion of
tokens, KV caches, attention, or parallelism meshes (\S\ref{sec:impl},
\S\ref{sec:evolution}).

Second, explicit hardware bindings make updates safe across captured graphs and GPU
ranks (\S\ref{sec:design_bindings}, Figure~\ref{fig:tx_protocol}). On each edit, the
control plane classifies every affected unit dependency by its hardware-binding
mode---live (read every step), by-address (device pointers baked into graphs),
or by-value (code branches or kernel choices frozen into graphs)---and picks the
lowest rung of a seven-rung action ladder that leaves no stale binding. It then
applies that action as one \emph{distributed transaction}: all GPU workers pause at a
common scheduler epoch, destroy dependent graphs before the buffers they
reference, and resume only after every worker acknowledges a durable
commit~\cite{gray2006consensus}, rolling back on error and freezing updates if
rollback fails.

Third, explicit state identity and cold-start verification make updates accountable
(\S\ref{sec:design_identity}). \rsinfer{} hashes declared code, configuration,
topology, and weights into a canonical state identity, so any trial reverts to a
named state. Because state units outlive reloads and carry history, candidates
are promoted only after numerical checks on a cold-started engine. Since
\rsinfer{} targets closed-loop RSI rather than hitless production upgrades,
every update except a live configuration toggle requires an idle engine, while
microkernel edits and sticky CUDA traps force a restart (\S\ref{sec:lessons}).

We evaluate \rsinfer{} on three open-weight 27B--1.0T models---1-GPU
\code{Qwen3.8-27B} (hereafter \code{Qwen3.8})~\cite{qwen2026qwen38}, 4-GPU
\code{DeepSeek-V4.1-Flash-1017} (\code{DS4.1})~\cite{deepseek2026v41}, and 4-GPU
\code{MiMo-V2.6} (\code{MiMo2.6})~\cite{mimo2026mimov26}---with one $+19/{-}13$-line
framework-core edit across bring-up and zero during RSI (\S\ref{sec:eval}).
\rsinfer{} commits code and configuration edits in 1.00--2.22\,s on one GPU
($32\times$--$99\times$ faster than warm SGLang and vLLM restarts) and 4-GPU
graph reloads in a 5.18\,s median (Figure~\ref{fig:eval_overhead}), while hiding
its $3.41\,\mu$s/step host checks behind GPU overlap (\S\ref{sec:eval_reload}).
Bounded TLA+ verification (\S\ref{sec:design_bindings}) and over 630
automated tests find zero safety violations. During live RSI, \rsinfer{}
blocks 12 silently corrupting GPU kernels, reverts regressions with zero HBM
residue, and catches a warm-masked cold-start bug (\S\ref{sec:eval_safety},
Table~\ref{tab:bug_taxonomy}). With these guarantees, 4--12\,h autonomous RSI
campaigns evolve \rsinfer{} past hand-tuned SGLang and prefix-cached DeepInfer
across all three models: on \code{Qwen3.8}, cutting cached median
time-to-first-token (TTFT) up to $3.0\times$ and raising decode and
speculative throughput up to 7.7\% and 10.8\% (Figure~\ref{fig:eval_qwen38});
on \code{DS4.1}, raising unseen 256K AgentX~\cite{semianalysis2026agentx}
output throughput by 19.0\%--31.8\% (Figure~\ref{fig:eval_ds1017}); and on
\code{MiMo2.6}, reaching $1.74\times$ peak output throughput and
$5.2\times$--$12.4\times$ lower P99 TTFT (Figure~\ref{fig:eval_mimo26}).
\rsinfer{} is open-sourced at \url{https://github.com/open-agent-infra/RSInfer}.

\section{Background and Motivation}
\label{sec:background}

\subsection{Agent-Driven RSI for LLM Serving}
\label{sec:bg_rsi}

Achieving peak LLM inference performance requires co-optimizing the serving
stack for each model, accelerator, and workload. Recent LLMs combine hybrid
linear and sparse attention, MoE routing, conditional memory tables, and
speculative heads~\cite{yang2025gated,sun2024yoco,cheng2026engram,li2024eagle},
under traffic from low-latency chat to multi-turn agentic sessions with shared
prefixes and subagent fan-outs~\cite{kimi2025k2,semianalysis2026agentx}. Within
a deployment, bottlenecks routinely span components: on a 4-GPU data- and
expert-parallel (DP+EP) MoE server, uncoordinated prefill chunks on one rank
stall decoding ranks at per-layer collective barriers (\S\ref{sec:eval_ds1017}),
demanding joint edits to scheduling, prefix-state restoration, CUDA graphs, and
kernels. Relying on human engineers to repeat such cross-layer tuning across
evolving models and traffic does not scale, whereas kernel
agents~\cite{ouyang2025kernelbench,lange2025aicuda} tune only
isolated low-level operators on fixed offline shapes.

Agent-driven \emph{Recursive Self-Improvement} (RSI)~\cite{seis2026,deng2026infradev} addresses both limits by placing an
external coding agent in a closed loop around a live serving engine. Each
iteration inserts temporary probes to localize bottlenecks on real traffic,
synthesizes a candidate policy, cache, or Triton/CUDA kernel edit, evaluates
numerical equivalence and latency-throughput performance, and keeps or reverts
the change. Unlike human release cycles, agent-driven RSI updates every few
minutes instead of weekly, routinely generates regressive or numerically drifted
trials that must revert cleanly, and mutates a stateful multi-GPU server holding
hundreds of gigabytes of weights and caches rather than stateless unit tests.

To see what updates an agent makes during RSI, we tuned
\code{DS4.1}~\cite{deepseek2026v41} on a 4$\times$SM100 server using an
autonomous coding agent driven by a frontier model. We analyze a 4-hour tuning
trace (\S\ref{sec:eval_reload}), omitting the time spent applying each edit to
the serving engine so the timeline isolates pure agent activity under idealized
zero-cost updates (Figure~\ref{fig:bg_trace}). We cross-check these behaviors
against a second autonomous campaign on 1$\times$SM100 serving
\code{Qwen3.8}~\cite{qwen2026qwen38} (\S\ref{sec:eval_safety}), consistent
with the iterative editing patterns reported by SEIS~\cite{seis2026}. Across four
consecutive phases, the agent first instrumented workers with
temporary diagnostic probes to locate prefill stalls, next tuned scheduling and
expert-placement policies, then added a custom CUDA extension for a
vocab-parallel output head, and finally overlapped decode operations across
multiple CUDA streams alongside a frontend configuration change. Three
observations stand out. First, updates span the full serving stack---frontend,
scheduler, worker logic, kernels, CUDA graphs, and cache settings---often
coupling edits across layers. Second, updates arrive at high cadence, totaling
95 changes in 4.0\,h (${\sim}$1 per 2.5\,min). Third, candidate edits
frequently fail or regress: the 4-GPU trace includes five rollbacks and an
invalid edit rejected before execution, while the single-GPU campaign discarded
over a dozen regressive or buggy kernels.

\subsection{Why Existing Engines Fall Short for RSI}
\label{sec:bg_failures}

\begin{figure}[t]
  \centering
  \includegraphics[width=0.7\columnwidth]{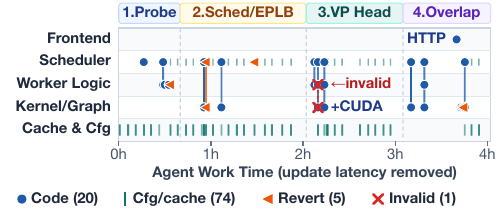}
  \caption{Idealized zero-cost-update view of a 4.0\,h autonomous optimization session on 4$\times$SM100 \code{DS4.1}. Omitting update latency exposes 95 full-stack updates spanning all five engine layers, including live diagnostic probes, coupled cross-layer edits, five reverts, and one invalid edit.}
  \label{fig:bg_trace}
\end{figure}

Existing LLM serving engines, such as vLLM~\cite{kwon2023vllm},
SGLang~\cite{zheng2024sglang}, and DeepInfer~\cite{deepinfer2026}, are built
around infrequent, vetted human releases, assuming an engine server boots once
and runs static code until replaced. This design is ill-suited for 
rapid, trial-and-error RSI, resulting in three structural
faults.

\begin{figure}[t]
  \centering
  \includegraphics[width=0.7\columnwidth]{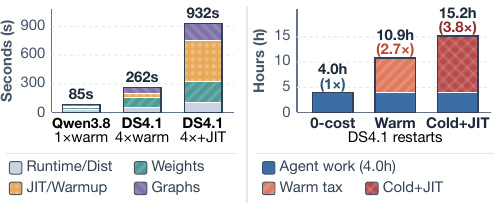}
  \caption{Restart cost on SGLang 0.5.23 with default CUDA graphs. (a)
  Single-restart latency breakdown on 1$\times$SM100 \code{Qwen3.8} (warm)
  and 4$\times$SM100 \code{DS4.1} (warm and cold
  plus kernel JIT/autotune). (b) End-to-end time for the 95 updates in
  Figure~\ref{fig:bg_trace} via full restarts.}
  \label{fig:bg_coldstart}
\end{figure}

\paragraph{Full restarts dominate iteration time.}
Existing engines must restart the server process to apply general code or
configuration edits, because they bind lightweight Python and kernel modules to
the same OS process holding multi-hundred-gigabyte weights, memory pools,
communicators, and captured CUDA graphs. Even when checkpoints reside in the
host page cache and compiled kernel caches are populated, a warm restart of
SGLang 0.5.23 with default CUDA graphs takes 85\,s on 1$\times$SM100 for
\code{Qwen3.8} and 262\,s on 4$\times$SM100 for \code{DS4.1}
(Figure~\ref{fig:bg_coldstart}a), as the new process reloads weights into GPU
memory, recaptures CUDA graphs, and reinitializes the runtime. A cold restart
from uncached storage raises \code{DS4.1} startup to 15.5\,min (932\,s).
Across the 95 updates in Figure~\ref{fig:bg_trace}, serial restarts
would stretch the 4.0\,h session to 10.9\,h (2.7$\times$) under warm restarts
and to 15.2\,h (3.8$\times$) with cold restarts and kernel-edit JIT rebuilds
(Figure~\ref{fig:bg_coldstart}b). Existing engine hooks, such as \code{refit}
RPCs that overwrite weight tensors in place and \code{sleep}/\code{wake} modes
that offload and restore GPU memory pools without exiting the process, cannot
avoid restarts because they update only tensors, not code or config.

\begin{table}[t]
  \centering
  \footnotesize
  \caption{SM100 live-patching experiments grouped into safety failures and accountability (versioning/revert) failures.}
  \label{tab:gpu_failure_modes}
  \setlength{\tabcolsep}{10pt}
  \begin{tabular}{@{} >{\raggedright\arraybackslash}p{5cm} >{\raggedright\arraybackslash}p{7cm} >{\raggedright\arraybackslash}p{3cm} @{}}
    \toprule
    \textbf{Live-Patching Action} & \textbf{Observed Behavior (SM100)} & \textbf{Failure Mode} \\
    \midrule
    \multicolumn{3}{@{}l}{\textbf{Safety (Single- and Multi-GPU)}} \\
    \addlinespace[1.5pt]
    Free/rebind HBM under graph & Replays stale/garbage HBM; scalar edits ignored & Zero CUDA errors \\
    \addlinespace[1.5pt]
    Unload kernel under graph & Executes unloaded machine code after GC & Zero CUDA errors \\
    \addlinespace[1.5pt]
    Clear cuBLAS workspaces & Corrupts sibling-stream graphs (76.2\% mismatch) & Zero CUDA errors \\
    \addlinespace[1.5pt]
    Rewrite \texttt{.py} within 1\,s & \texttt{.pyc} mtime race imports stale bytecode & Silent stale code \\
    \addlinespace[1.5pt]
    Unsynced rank reload/abort & Peers hang in \texttt{all\_gather} or skew expert maps & Hang / silent skew \\
    \midrule
    \multicolumn{3}{@{}l}{\textbf{Accountability (Versioning and Revert)}} \\
    \addlinespace[1.5pt]
    Recapture graphs / streams & $+1.36$\,GiB/reload pool leak; workspace growth & Delayed OOM \\
    \addlinespace[1.5pt]
    Revert $46.2$\,GiB pool (85\% HBM) & $1.8$\,GiB alloc splits cached block; revert fails & Rollback OOM \\
    \addlinespace[1.5pt]
    Reload over warm batch state & Warm state masks bug (0/355 cold replays) & Masked defect \\
    \bottomrule
  \end{tabular}
\end{table}

\paragraph{In-place patching is unsafe.}
To avoid restart delays, one might hot-patch a running engine in place by
reloading modules or replacing functions inside live worker processes. This,
however, can be unsafe because GPU serving engines bake code, memory addresses,
and coordination assumptions into long-lived device state that live patches
cannot update atomically, producing two failure classes
(Table~\ref{tab:gpu_failure_modes}, top). 

\emph{1) On a single GPU}, in-place edits
silently corrupt inference outputs without raising any runtime error. Serving
engines achieve low latency through \emph{early hardware binding}: captured CUDA
graphs freeze device pointers, kernel binaries, and workspaces into opaque
command buffers without replay validation, and engines lack dependency metadata
to trigger recapture when an edit invalidates them. In our experiments on SM100
GPUs (Table~\ref{tab:gpu_failure_modes}), freeing a graph-bound tensor or unloading a
kernel leaves active graphs reading garbage memory or executing unloaded machine
code with zero CUDA errors. Clearing PyTorch's shared cuBLAS workspace cache
corrupts sibling-stream graphs (76.2\% logit mismatch, \S\ref{sec:eval_safety});
and editing a Python file twice within one second hits bytecode timestamp races
that silently load stale code.

\emph{2) Across multiple GPUs}, unsynchronized in-place updates either deadlock the
server or leave ranks silently out of sync. Distributed workers synchronize at
every transformer layer through lockstep collectives (\code{all\_reduce},
\code{all\_gather}, and symmetric-memory MoE kernels). If ranks switch versions
on different steps or one rank fails mid-update on a buggy kernel, surviving
peers hang inside collective barriers until multi-minute timeouts expire
(\S\ref{sec:lessons}). Partial reloads also silently violate cross-rank
invariants: reloading model code after online expert load balancing reset
routing maps while physical weights stayed migrated, scrambling outputs with
zero communication errors. Because vLLM, SGLang, and DeepInfer neither track
hardware bindings nor coordinate multi-rank transitions, all three suffer from
both failure classes.

\paragraph{Unversioned, residual state breaks trial accountability.}
Chaining dozens of RSI trials requires accountability. Every measurement must
reflect only the active candidate, and failed trials must revert cleanly to a
known baseline (Table~\ref{tab:gpu_failure_modes}, bottom). However, existing
serving engines provide no accountability because live updates go unversioned
and leave residual state behind. First, engines maintain no canonical state
identity over active code, configuration, topology, and migrated weights. Once a
live worker is patched, restoring source files on disk neither verifies what
state the worker runs nor ties measurements to a reproducible version. Second,
in-place reloads fail to reclaim GPU and C++ state on rollback. In our
experiments (Table~\ref{tab:gpu_failure_modes}, bottom), recapturing CUDA graphs
leaked $1.36$\,GiB per reload in private pools even as PyTorch's allocation
counter (\code{memory\_allocated}) stayed flat. Repeated reloads also accumulate
unfreed stream workspaces, while PyTorch's C++ operator registry
(\code{torch.library}) rejects duplicate registrations on a second reload. Under
high HBM utilization (85\% in our experiments), allocator fragmentation can
block rollback itself (\S\ref{sec:lessons}). When an update frees a $46.2$\,GiB
memory pool, PyTorch keeps the block in its cache rather than returning it to
CUDA. If a single small allocation splits that cached block, neither the new
pool nor the old pool fits contiguously, and both the update and its rollback
fail with out-of-memory (OOM) errors despite ample free HBM. Third, residual
state contaminates subsequent trials and masks bugs. In our single-GPU campaign,
a faulty edit relied on internal buffers that earlier traffic had already
populated. The patch passed every test when hot-reloaded onto the warm server,
yet failed every graph replay on a clean restart (\S\ref{sec:eval_safety}).

\subsection{Requirements and Why Retrofitting Fails}
\label{sec:bg_requirements}
\label{sec:bg_dsu}

\paragraph{Design requirements.}
Overcoming the failures in \S\ref{sec:bg_failures} imposes three requirements.
First, updates must be \emph{fast} (\textbf{R1}): scheduler, cache, model, and
kernel edits must apply in seconds---well below \S\ref{sec:bg_rsi}'s 2.5-minute
interval---without hurting steady-state throughput or latency. Second, updates
must be \emph{safe} (\textbf{R2}): workers must never execute against stale
hardware bindings, freed memory, or cleared workspaces, and updates must commit
or roll back across all ranks at a shared step boundary, failing closed when a
rank faults. Third, trials must be \emph{accountable} (\textbf{R3}): every
measurement must map to a canonical state identity over code, configuration,
topology, and weights, rollbacks must avoid leaks and fragmentation OOMs, and
validation must not depend on prior trials.

Existing engines force a choice between slow restarts (violating R1) and unsafe,
unaccountable live patches (violating R2 and R3). A natural question is whether
an existing engine can be retrofitted to satisfy R1--R3---by moving GPU state
out of process, applying host-level dynamic updating, or adding custom reload
hooks---rather than building a new engine. As we examine next, all three
retrofits fall short.

\paragraph{Moving GPU state out of process still stalls restarts.}
Following microreboots~\cite{candea2004microreboot}, one could
externalize GPU state so workers restart around it via
\code{fork()} or CUDA IPC. Yet serving state cannot be detached from the
worker's CUDA context. CUDA forbids \code{fork()} after context creation, and
CUDA IPC exports only static allocations, excluding expandable virtual-memory
arenas for paged KV pools and NVLink symmetric-memory windows for MoE and
lookup. Even with shared weights, a respawned worker must rebuild its CUDA
context, NCCL communicators, and CUDA graphs. Since weight loading is under half
of a restart (Figure~\ref{fig:bg_coldstart}a), respawning still fails R1.

\paragraph{Host-level dynamic updating misses GPU state and collectives.}
Keeping state in the worker preserves its CUDA context, pointing to dynamic
software updating (DSU). Native updaters (Ksplice~\cite{arnold2009ksplice},
Kitsune~\cite{hayden2012kitsune}) and managed or plugin runtimes
(Erlang/OTP~\cite{armstrong2007erlang}, Cordis~\cite{cordis2024}) swap code in
place by redirecting host references and migrating host heaps at one process's
quiescent point. GPU serving breaks these assumptions. Captured CUDA graphs
freeze kernel binaries and device pointers on the GPU, replaying without host
dispatch or staleness checks. Private graph pools, stream workspaces, and C++
registries sit outside host heaps, leaving residue on rollback. Per-process
quiescence further lets ranks switch versions on different steps and hang or
skew in collectives. Host DSU thus preserves R1 only by sacrificing R2 and R3.

\paragraph{Custom reload hooks are unsound on existing engines.}
Finally, adding GPU-aware graph-teardown and module-reload hooks to vLLM,
SGLang, or DeepInfer works only if they cover all live state an edit affects.
Yet these engines run monolithic workers without declared or checked state
boundaries: across hundreds of files, modules import peers directly (retaining
old function references), share state via Python globals, C++ registries, and
aliased tensor views, and read configuration in graph-captured branches.
Without enforced ownership and dependency rules, no check ensures hand-written
hooks invalidate every affected buffer and graph, and one miss silently
reintroduces the failures in Table~\ref{tab:gpu_failure_modes}.

\section{\rsinfer{} Overview}
\label{sec:overview}

We present \rsinfer{}, a multi-GPU LLM serving engine re-architected for
closed-loop RSI. It exposes live mutation as a transactional operation,
\code{apply}, through which an external coding agent hot-updates engine code or
configuration across GPU ranks while keeping weights, memory pools, and
communicators resident. We first present three key designs that make updates
fast, safe, and accountable, meeting R1--R3 (\S\ref{sec:insights}). We then
trace \rsinfer{}'s architecture, serving path, and update workflow
(\S\ref{sec:arch_overview}). We detail each mechanism in \S\ref{sec:mechanisms}.

\subsection{Three Key Designs}
\label{sec:insights}

\paragraph{Decoupling state and logic lifetimes (R1).}
Keeping persistent state resident while reloading mutable logic inside each
serving process lets \rsinfer{} hot-update code in seconds without taxing
inference, meeting R1.
During RSI, weights, memory pools, radix caches, and communicators rarely
change, whereas schedulers, model wiring, and kernels mutate frequently.
\rsinfer{} therefore splits components into pinned \emph{state units} and stateless
\emph{logic units} atop a domain-agnostic \emph{microkernel}
(\S\ref{sec:design_units}). On an edit, only affected logic units reload
in the live CUDA context while state units stay resident, avoiding restarts. The
microkernel mediates units only on load and reload and encodes no model or
parallelism semantics, so steady-state serving pays zero indirection cost and
new models evolve without core restarts.

\paragraph{Turning hardware bindings into checked contracts (R2).}
Making GPU dependencies explicit and applying updates as one cross-rank
transaction prevents silent corruption and collective hangs, meeting R2. Unlike
host pointers redirected in place~\cite{arnold2009ksplice,hayden2012kitsune},
captured CUDA graphs freeze device addresses and kernel code on the GPU and must
be recaptured when invalidated (\S\ref{sec:bg_dsu}). \rsinfer{} statically
rejects undeclared state, imports, and captures, and classifies each dependency as
\emph{live} (read per step on CPU), \emph{by-address} (device pointers in
graphs), or \emph{by-value} (code or kernels frozen in graphs)
(\S\ref{sec:design_bindings}). From these contracts, \rsinfer{} derives the
\emph{minimal safe update}, destroys invalidated graphs before their buffers,
and guards replay with an $O(1)$ staleness check. Across GPUs, all ranks pause
at a shared step boundary to commit or roll back together, failing closed if
rollback fails (\S\ref{sec:design_bindings}).

\paragraph{Pairing state identity with cold-start verification (R3).}
Versioning live state, reverting cleanly, and validating candidates from scratch
prevent rollback failures and residual-state bias, meeting R3. \rsinfer{}
therefore hashes code, configuration, topology, and weights into a
\emph{canonical state identity}, tying each trial and revert to an exact
version. On revert, it unwinds unit side effects and releases GPU buffers in
reverse order, avoiding leaks and fragmentation OOMs
(\S\ref{sec:design_units}--\S\ref{sec:design_bindings}). Because warm state
units survive reverts and can mask initialization bugs
(Table~\ref{tab:gpu_failure_modes}), \rsinfer{} promotes a milestone candidate
only after \emph{asynchronous} numerical checks on a cold-started engine (cold
verifier), without stalling exploration (\S\ref{sec:design_identity}).

\subsection{Architecture Overview}
\label{sec:arch_overview}

\begin{figure}[t]
  \centering
  \includegraphics[width=0.8\columnwidth]{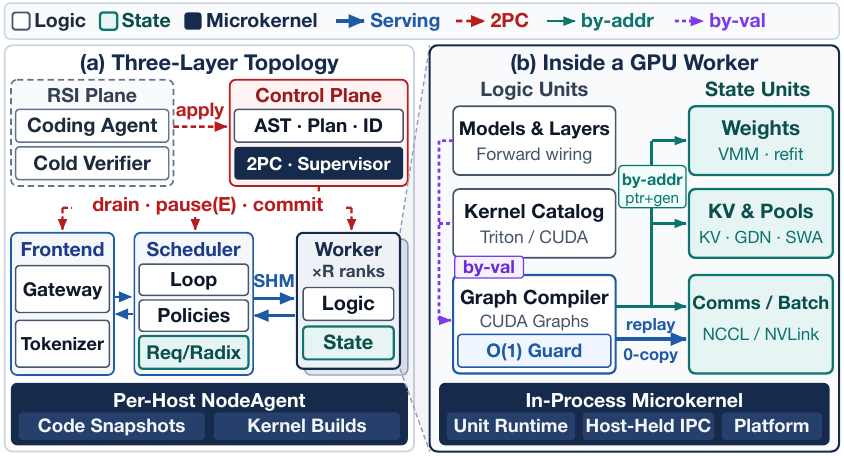}
  \caption{\rsinfer{} architecture. (a) The RSI and off-path control planes sit
  above the engine, with a per-host NodeAgent below. (b) Inside a GPU worker,
  captured graphs bind by-value (\code{by-val}) to logic units and by-address
  (\code{by-addr}) to pinned state units atop the microkernel, guarded by an
  $O(1)$ replay check.}
  \label{fig:arch_map}
\end{figure}

\paragraph{Architecture and serving path.}
\rsinfer{} keeps mutation off the serving path across processes and inside
workers (Figure~\ref{fig:arch_map}). In Figure~\ref{fig:arch_map}a, an external
\emph{RSI plane} (coding agent and cold verifier) and an off-path \emph{control
plane} (validation, planning, identity, and 2PC) sit above the engine, while a
per-host \emph{NodeAgent} stages read-only snapshots and builds kernels out of
process below. On the serving path, the \emph{frontend}, a \emph{scheduler} with
request and radix state units, and \emph{GPU workers} communicate over
microkernel-owned shared memory that survives reloads, exchanging flat binary
step records without Python serialization. Inside each worker
(Figure~\ref{fig:arch_map}b), every step runs one $O(1)$ replay guard check and
replays CUDA graphs zero-copy against pinned by-address state units.

\paragraph{Live update (\code{apply}) workflow.} The coding agent submits code
or configuration edits to the control plane via \code{apply}
(Figure~\ref{fig:arch_map}a). Each \code{apply} call validates, plans, and
stages the edit while the engine serves active state identity $I_0$: live
configuration toggles take effect on the next step without draining requests,
whereas code, graph, or state edits synchronize ranks. Suppose the agent edits a
decode kernel on $I_0$. The control plane runs static abstract syntax
tree (AST) and manifest checks, computes candidate identity $I_1$, and queries
the \emph{planner}. Because graphs bind by-value to the kernel catalog while
state unit addresses stay fixed, it schedules a logic unit reload and graph
recapture (\S\ref{sec:design_bindings}). While $I_0$ remains live,
NodeAgents stage a read-only snapshot and compile CUDA C++ kernels out of
process (\S\ref{sec:design_bindings}). The control plane then drains the
frontend and pauses the scheduler at retired epoch $E$ so overlapped workers
halt at one step and synchronize GPUs. Workers destroy stale graphs before
unloading old kernels, reload edited logic units, and recapture graphs.
Once all ranks succeed, the control plane persists a commit and runs
a two-round commit/resume barrier so ranks enter $I_1$ collectives together.
Pre-commit errors unwind all ranks to $I_0$; failed unwinds freeze the engine
(\S\ref{sec:design_bindings}). The agent then benchmarks $I_1$, reverting on
regression or submitting milestone $I_1$ to the cold verifier for asynchronous
numerical checks.

\section{Core Mechanisms}
\label{sec:mechanisms}

In this section, we detail three core mechanisms that realize \rsinfer{}'s
three key designs (\S\ref{sec:insights}): microkernel-based unit isolation
(\S\ref{sec:design_units}), binding-driven transactional updates
(\S\ref{sec:design_bindings}), and state identity with cold
verification (\S\ref{sec:design_identity}).

\subsection{Microkernel-Based Unit Isolation}
\label{sec:design_units}

To realize \rsinfer{}'s first key design---decoupling state and logic lifetimes
(\S\ref{sec:insights}, R1)---persistent GPU state and hot-swappable code must
coexist in the same processes without sacrificing isolation, serving speed, or
model generality. Doing so requires enforceable unit boundaries, residue-free
Python/C++ reloads, reload-surviving IPC, and model-agnostic unit contracts.

\begin{figure}[t]
  \centering
  \includegraphics[width=0.8\columnwidth]{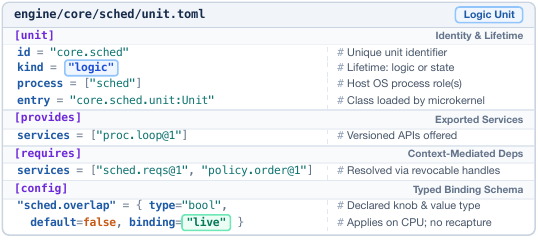}
  \caption{Excerpt of a unit manifest (\code{unit.toml}) for the scheduler logic
  unit, declaring its lifetime kind, host process, service contract, and config
  binding.}
  \label{fig:manifest}
\end{figure}

\paragraph{Declarative unit manifests and lifetime rules.}
Python modules neither separate stateful GPU resources from mutable logic nor
declare cross-module dependencies. \rsinfer{} therefore requires every component
outside the fixed microkernel to provide a \emph{unit manifest}, \code{unit.toml}
(Figure~\ref{fig:manifest}), declaring its lifetime \code{kind} (state or
logic), host process, the services it provides and requires, and typed
configuration bindings. The microkernel enforces distinct rules by lifetime:
state units initialize once in the worker's CUDA context
and mutate data only through explicit operations---such as weight \code{refit}
or pool growth---that keep virtual addresses fixed, whereas logic units hold no
persistent fields and rebuild cleanly from declared inputs on any reload.

\paragraph{Transactional runtime context for residue-free reloads.}
Reloading Python and PyTorch code in place risks two failures: aborted loads and
re-imports leave partial hooks or crash append-only C++ registries such as
\code{torch.library} (\S\ref{sec:bg_failures}), while raw references and
closures retain stale code and dead GPU buffers. Extending plugin-kernel
isolation~\cite{cordis2024} to GPU runtimes, the microkernel mediates all unit
interactions through a per-unit runtime context rather than direct imports.
Units register services, configuration hooks, and custom operators through their
context, which places operators in a versioned kernel catalog instead of global
C++ schemas and logs matching \emph{undo} actions on a LIFO stack. On a load
exception, the microkernel unwinds completed steps in reverse order and restores
the prior module. Service lookups return proxy handles rather than raw
references: when a provider reloads, the microkernel rebinds dependents in
dependency order and invalidates old handles. Handle checks take $O(1)$ host
time per step, incurring negligible overhead (\S\ref{sec:eval_reload}) and zero
indirection in captured CUDA graphs.

\paragraph{Reload-surviving, zero-copy shared-memory IPC.}
If scheduler and worker logic units owned their IPC channels, reloading either
unit would drop cross-process connections, while passing token and page batches
as Python objects would add per-step serialization overhead. \rsinfer{} avoids
both by hosting \emph{shared-memory ring channels} inside the persistent microkernel:
when a scheduler or worker reloads at an idle pause, the channel
mapping stays open and the new unit resumes at the paused step counter. On the
serving path, processes exchange flat binary arrays as zero-copy buffer views,
avoiding Python serialization to sustain one-step overlap (\S\ref{sec:eval_reload}).

\paragraph{Schema-open contracts against model lock-in.}
Modular units still cause \emph{architectural lock-in} if their shared
interfaces hard-code Transformer assumptions such as fixed KV shapes or
token-only step messages. \rsinfer{} therefore keeps cross-unit contracts
\emph{schema-open} in three ways. First, step records carry extensible maps of
named binary arrays, letting features like speculative decoding attach per-step
metadata without IPC changes. Second, memory pools allocate declared byte
layouts and per-sequence slots under a shared budget ledger, supporting
recurrent states and compressed attention caches without altering pool APIs.
Third, scheduler and worker interfaces index batches by parallel domain,
treating single-GPU serving as one DP/EP domain (\S\ref{sec:eval_expressiveness}).

\subsection{Binding-Driven Transactional Updates}
\label{sec:design_bindings}

To realize \rsinfer{}'s second key design---turning hardware bindings into
checked contracts (R2)---each \code{apply} call runs a three-stage control-plane
pipeline: (1) static admission checks reject undeclared dependencies, (2) a
binding-driven planner picks the lowest-disruption rung on a seven-rung action
ladder, and (3) an epoch-aligned transaction commits multi-rank updates
atomically. To catch crash and message interleavings that end-to-end
tests miss, \rsinfer{} verifies this protocol offline with bounded TLA+ models
and trace-replay tests.

\paragraph{Stage~1: static boundary checks.}
When an agent submits an edit, the control plane first runs static checks to
verify that unit manifests (\S\ref{sec:design_units}) capture every dependency
and stateful operation in candidate code.
Without importing or executing the candidate, it
cross-checks each module's AST against its manifest. First, it rejects direct
cross-unit imports so units share only declared services and stateless types.
Second, it forbids mutable module globals, confining persistent state to state
units. Third, it verifies that every configuration read and required service
matches a declared owner or provider. Fourth, it restricts CUDA graph capture
to graph-compiler units and requires explicit declarations for non-unloadable
native extensions. The control plane aborts any violation with zero worker pause
and forwards only clean edits to Stage~2.

\begin{figure}[t]
  \centering
  \includegraphics[width=0.7\columnwidth]{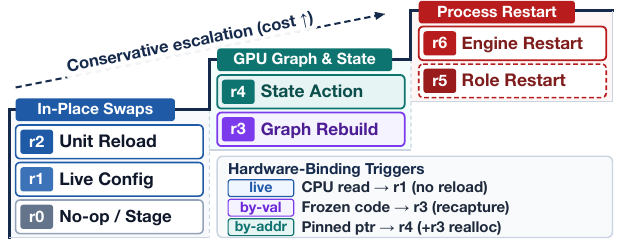}
  \caption{Seven-rung action ladder derived deterministically from candidate
  edits and tracked hardware bindings. Lower rungs apply in place with minimal
  scope; edits that cannot be proven narrower conservatively escalate upward.}
  \label{fig:action_ladder}
\end{figure}

\paragraph{Stage~2: binding-driven action ladder.}
Once admission checks pass, the planner intersects the edit with live dependency
graphs and their three binding modes (\S\ref{sec:insights}) to pick the lowest
safe rung on a seven-rung action ladder (Figure~\ref{fig:action_ladder}). The
ladder orders rungs \code{r0}--\code{r6} by increasing runtime disruption---from
zero-pause staging to a full engine restart---across three tiers. First,
\emph{in-place swaps} avoid graph recapture and restarts: \code{r0} stages
unused or independent units without draining, \code{r1} applies live CPU
parameters on the next step without reloading, and \code{r2} drains requests to
reload affected logic units. Second, \emph{GPU graph and state updates} keep
worker processes alive: \code{r3} recaptures CUDA graphs when by-value code,
kernels, or branches change, whereas \code{r4} runs explicit state unit actions
such as weight refit, pool growth, or expert migration. Each state unit tracks
an address generation counter so fixed-address mutations stay at \code{r4} with
by-address graphs intact, adding \code{r3} recapture only when reallocation
advances the generation. Third, \emph{process-restart} rungs handle changes that cannot
unload in place: \code{r5} restarts affected role processes for native-extension
or topology edits, while \code{r6} rejects live mutation and requires an engine
restart for microkernel edits. When static analysis cannot prove a narrower
scope, the planner escalates up the ladder. At runtime, workers also run an
$O(1)$ replay guard to verify unit, address-generation, and kernel-catalog
versions before each step (\S\ref{sec:eval_safety}).

\begin{figure}[t]
  \centering
  \includegraphics[width=0.7\columnwidth]{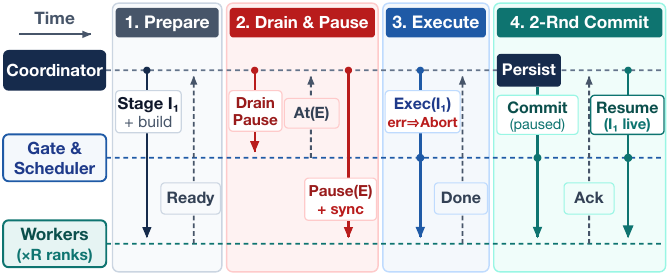}
  \caption{Epoch-aligned two-phase change transaction from active engine version
  $I_0$ to candidate $I_1$. Staging and CUDA compilation run out of process
  during Prepare while $I_0$ serves live; all ranks pause at a common epoch $E$
  for Execute, followed by a durable two-round Commit/Resume barrier.}
  \label{fig:tx_protocol}
\end{figure}

\paragraph{Stage~3: epoch-aligned multi-rank transaction.}
After planning, the control plane applies \code{r0}--\code{r1} without draining
and escalates \code{r6} to an engine restart. For \code{r2}--\code{r5}, its
coordinator runs a four-phase transaction from active identity $I_0$ to
candidate $I_1$ (Figure~\ref{fig:tx_protocol}) so lockstep GPU ranks never
skew or diverge in collectives (Table~\ref{tab:gpu_failure_modes}). In Phase~1
(Prepare), each host's NodeAgent stages a read-only, content-addressed snapshot
to avoid stale \code{.pyc} timestamp races and compiles CUDA extensions out of
process while $I_0$ continues serving. In Phase~2 (Drain \& Pause), the
coordinator drains requests, pauses the scheduler at retired epoch $E$,
and---because one-step overlap leaves workers behind the scheduler---halts every
worker after $E$ with device synchronization. In Phase~3 (Execute), workers
apply the planned rung, destroying invalidated graphs before freeing buffers and
flushing PyTorch's caching allocator before pool reallocation or rollback to
prevent pool leaks and fragmentation OOMs (\S\ref{sec:eval_safety}). On error,
the coordinator unwinds all ranks in reverse order. In Phase~4 (Two-Round
Commit), one-round two-phase commit~\cite{gray2006consensus} would let an early
rank unpause on \code{Commit} and enter $I_1$ collectives while peers still held
$I_0$. Instead, the coordinator persists the commit decision, broadcasts
\code{Commit} in Round~1 while ranks stay paused, and broadcasts \code{Resume}
in Round~2 only after all ranks acknowledge. If rollback fails or a rank traps
in a collective, the coordinator fails closed into \code{recovery\_required}.

\paragraph{Offline TLA+ verification and trace replay.}
A single state-machine flaw in Stage~3's transaction protocol can cause
cross-rank split-brain or silent rollback corruption, especially under delayed
aborts, duplicate RPCs, \code{r5} role restarts, and back-to-back updates that
end-to-end GPU tests miss. We therefore specify \rsinfer{}'s coordinator,
worker, sequential-transaction, and restart state machines offline in four
bounded TLA+ models~\cite{lamport2002specifying}. The models enforce two
distinctions to catch silent faults: separating reported identity from effective
runtime state exposes false rollbacks that restore an old label over mutated
state, and separating heartbeat timeouts from confirmed exits prevents a
replacement worker from writing shared resources while its predecessor is still
alive. Exhaustive TLC checking~\cite{yu1999tlc} explores $4{,}743$ reachable
states with zero safety violations and catches all 17 planted protocol mutants,
confirming that the invariants reject faulty transitions. Finally, 59
trace-replay tests drive TLC traces event by event against our Python handlers
and uncovered four implementation bugs during development. The models verify
bounded multi-rank safety, not arbitrary-scale liveness or storage corruption.

\subsection{State Identity and Cold Verification}
\label{sec:design_identity}

Whereas \S\ref{sec:design_units}--\S\ref{sec:design_bindings} make each
individual \code{apply} fast and safe on warm workers, an RSI session chains
dozens of sequential trials. To realize \rsinfer{}'s third key design---pairing
state identity with cold-start verification for accountable RSI
(\S\ref{sec:insights}, R3)---the control plane versions every live trial with a
canonical state identity, while an external cold verifier validates milestone
candidates from scratch without stalling exploration.

\paragraph{Canonical state identity.}
In an RSI session that mixes code edits, live configuration overrides, kernel
builds, and weight refits, source files on disk cannot by themselves identify
the active state of a running server (\S\ref{sec:bg_failures}). Before applying
a candidate (\S\ref{sec:design_bindings}), the control plane canonically
encodes and hashes all six declared inputs into a deterministic 64-bit SHA-256
prefix, covering source and unit-manifest hashes ($\mathcal{F}_{\text{src}}$),
effective configuration ($\mathcal{C}_{\text{cfg}}$), dependency locks
($\mathcal{D}_{\text{lock}}$), parallelism topology ($\mathcal{T}_{\text{topo}}$),
weight and artifact manifests ($\mathcal{A}_{\text{weights}}$), and hardware
metadata ($\mathcal{P}_{\text{hw}}$):
\begin{equation}
\begin{aligned}
  \mathrm{Identity}(I) &= \operatorname{SHA256}_{[:16]}\big(\operatorname{Encode}( \\
  &\quad \mathcal{F}_{\text{src}},\, \mathcal{C}_{\text{cfg}},\, \mathcal{D}_{\text{lock}},\, \mathcal{T}_{\text{topo}},\, \mathcal{A}_{\text{weights}},\, \mathcal{P}_{\text{hw}})\big).
\end{aligned}
  \label{eq:identity}
\end{equation}
Equation~\eqref{eq:identity} assigns every candidate ($I_0, I_1, \dots$) a
unique handle, tying each measurement to an exact version and ensuring that
reverting prior code and configuration restores the baseline identity. However,
because reverts keep state units warm (\S\ref{sec:design_units}), restoring a
baseline identity does not reset resident GPU state. \rsinfer{} addresses this
problem by pairing state identity with asynchronous cold-start verification. 

\paragraph{Asynchronous cold-start verification.}
Resident GPU pools and prior initialization state can mask cold-start bugs
(Table~\ref{tab:gpu_failure_modes}), yet cold-restarting the engine on every
trial would re-impose multi-minute startup delays
(Figure~\ref{fig:bg_coldstart}a) and violate R1. Because exploratory edits
frequently regress (\S\ref{sec:bg_rsi}), \rsinfer{} runs cold verification
\emph{asynchronously} and only on milestone candidates. When a trial improves live
benchmarks, the coding agent submits its identity-pinned archive $I_k$ to the
out-of-process cold verifier (Figure~\ref{fig:arch_map}a) and continues
exploring on the warm engine. On a cold boot, simple prompt checks remain
insufficient: in low-precision and MoE models, batch-size changes alter
reduction rounding and hide numerical kernel drift (\S\ref{sec:eval_safety}),
while serving bugs can surface only on fast paths. The cold verifier therefore
boots a clean engine at $I_k$ and checks outputs using batch-invariant
reference kernels~\cite{he2025nondeterminism}, comparing each fast path against
its unoptimized baseline---batched vs.\ single-request, CUDA graph vs.\ eager,
one-step overlap vs.\ synchronous, prefix-cache hit vs.\ cold prefill, and
multi-rank vs.\ single-rank---before promoting $I_k$.

\section{Implementation}
\label{sec:impl}

We implemented \rsinfer{} in ${\sim}64.6\text{k}$ lines of Python atop PyTorch
and NCCL, together with embedded CUDA C++, Triton~\cite{tillet2019triton},
TileLang~\cite{wang2025tilelang}, and FlashInfer~\cite{ye2025flashinfer}
kernels. Its stable, restart-only framework core totals ${\sim}10.1\text{k}$ lines:
${\sim}5.4\text{k}$ lines for the domain-agnostic in-process microkernel,
platform adapters, and POSIX shared-memory IPC (\S\ref{sec:design_units}), and
${\sim}4.7\text{k}$ lines for the control-plane process supervisor, transaction
coordinator, and per-host NodeAgent (\S\ref{sec:design_bindings}). Above this
core, 50 hot-reloadable units (12 state units and 38 logic units,
${\sim}54.5\text{k}$ lines) implement the
AST admission checker and action-ladder planner (\S\ref{sec:design_bindings}),
canonical state identity (\S\ref{sec:design_identity}), HTTP frontend,
schedulers, persistent KV and expert state pools, and model-specific layers and
kernels. Protocol verification adds 450 TLA+ lines and 59 replay tests
(\S\ref{sec:design_bindings}).

\paragraph{AI assistance disclosure.}
We used coding agents during development. Human authors designed the
architecture, unit contracts, binding model, and transaction protocol, and
reviewed every line of the framework core. Above this core, coding agents
authored and evolved the reloadable serving units as the RSI workload evaluated
in \S\ref{sec:eval}.

\section{Evaluation}
\label{sec:eval}

We evaluate \rsinfer{} around four questions: (1) Can coding agents evolve it to
outperform hand-tuned production engines (\S\ref{sec:eval_e2e})? (2) How fast do
live updates apply, and at what runtime overhead (\S\ref{sec:eval_reload})? (3)
Do safety and verification mechanisms prevent silent corruption and preserve
rollback and cold-start integrity (\S\ref{sec:eval_safety})? (4) Do the unit
contracts and framework core generalize across model architectures and
parallelism without a case-by-case redesign (\S\ref{sec:eval_expressiveness})?

\subsection{Experimental Setup}
\label{sec:eval_setup}

\begin{table}[t]
  \centering
  \caption{Evaluated models, parameter counts, checkpoint sizes, and GPU deployments (\texttt{DS4.1}: 552B MoE + 196B Engram).}
  \label{tab:eval_setup}
  \footnotesize
  \setlength{\tabcolsep}{1.7pt}
  \renewcommand{\arraystretch}{1.12}
  \begin{tabular}{@{}llll@{}}
    \toprule
    \textbf{Model} & \textbf{Params} & \textbf{Checkpoint} & \textbf{Deployment} \\
    \midrule
    \texttt{Qwen3.8} & 27B & 55.6\,GiB (BF16) & 1 GPU (SM100, TP1) \\
    \texttt{DS4.1} & 552B+196B & 475.2\,GiB (FP8/NVFP4) & 4 GPUs (SM100, DP4+EP4) \\
    \texttt{MiMo2.6} & 1.0T & 550\,GiB (FP8/MXFP4) & 4 GPUs (SM103, TP4+EP4) \\
    \bottomrule
  \end{tabular}
\end{table}

\paragraph{Models and platforms.}
We conduct three independent RSI campaigns across distinct LLM architectures and
GPU platforms (Table~\ref{tab:eval_setup}). These cover 64-layer hybrid
linear-attention~\cite{yang2025gated} \code{Qwen3.8}~\cite{qwen2026qwen38} on
one NVIDIA SM100 GPU, 40-layer \code{DS4.1}~\cite{deepseek2026v41} with sparse
MLA~\cite{deepseek2024v2,deepseek2025v32}, NVFP4~\cite{nvidia2025nvfp4} MoE, and
Engram lookup tables~\cite{cheng2026engram} across four NVLink~5 SM100 GPUs, and
70-layer \code{MiMo2.6}~\cite{mimo2026mimov26} with sliding-window attention
(SWA)~\cite{beltagy2020longformer} and MXFP4~\cite{rouhani2023mx} MoE across
four SM103 GPUs. 

\paragraph{RSI protocol.}
Each RSI campaign starts from a functional unit port of \rsinfer{} aligned in
serving features with its baseline engine, separating autonomous optimization
from initial bring-up. An external coding agent driven by Gemini~4.0 Carbon
profiles live bottlenecks and applies unit edits via \code{apply}
(\S\ref{sec:overview}), paired on \code{DS4.1} with an asynchronous kernel
agent for prefill operator optimization. Candidates must pass
numerical equivalence gates and clean-restart checks in the cold verifier before
promotion (\S\ref{sec:design_identity}).

\paragraph{Baselines.}
We compare \rsinfer{} against three hand-tuned production engines
with custom GPU kernels, CUDA graphs, and overlap scheduling:
DeepInfer~\cite{deepinfer2026}, SGLang~\cite{zheng2024sglang}, and
vLLM~\cite{kwon2023vllm}. On \code{DS4.1}, we use DeepInfer, DeepSeek's official
purpose-built engine. Because stock DeepInfer fetches Engram tables over
loopback RDMA, we also evaluate an enhanced variant (\code{DI+}) with local host-memory reads on
fixed-context sweeps and add an online C++ radix adapter on multi-turn AgentX
traces~\cite{semianalysis2026agentx} for matched prefix caching. We use SGLang
0.5.23 with native EAGLE/MTP~\cite{li2024eagle,deepseek2024v3} and radix caching
on \code{Qwen3.8}, production SGLang with DFLASH~\cite{chen2026dflash} and
110\,GiB/rank HiCache L2 write-through~\cite{sglang2025hicache} on
\code{MiMo2.6}, plus vLLM 0.26.0 for update latency (\S\ref{sec:eval_reload}).

\subsection{End-to-End Autonomous RSI Evolution}
\label{sec:eval_e2e}
\label{sec:eval_ds1017}

Across three autonomous campaigns with zero framework-core edits
(\S\ref{sec:eval_expressiveness}), we test whether hot-reloadable unit isolation
incurs any serving tax and whether live full-stack updates
unlock cross-layer gains beyond offline kernel tuning. Each campaign stresses a
distinct regime: 1-GPU \code{Qwen3.8} tests tight single-GPU headroom and graph
safety under hybrid attention; 4-GPU \code{DS4.1} (DP4+EP4) tests multi-rank
barrier coupling on multi-turn agentic traces; and 4-GPU \code{MiMo2.6}
(TP4+EP4) tests 12\,h \emph{unattended} co-design across host tokenization, L2
caching, and speculative graphs.

\begin{figure*}[t]
  \centering
  \includegraphics[width=\textwidth]{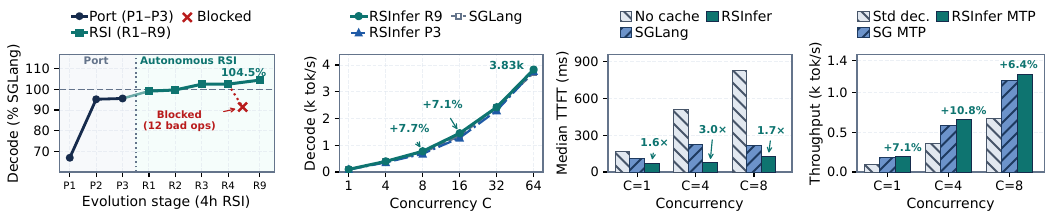}
  \caption{1-GPU \texttt{Qwen3.8} vs.\ SGLang 0.5.23. (a) Porting (\texttt{P1--P3}) 
  and RSI (\texttt{R1--R9}) decode trajectory (12 corrupt kernels blocked). 
  (b) HTTP decode scaling ($C{=}1$--$64$). (c) 3K prefix caching with GDN snapshots. 
  (d) EAGLE/MTP decode throughput.}
  \label{fig:eval_qwen38}
\end{figure*}

\paragraph{Beating a tight 1-GPU baseline (\code{Qwen3.8}).} RSI
pushes \rsinfer{} past SGLang in 4\,h across two stages
(Figure~\ref{fig:eval_qwen38}a). First, porting paged
attention~\cite{kwon2023vllm}, GatedDeltaNet (GDN)~\cite{yang2025gated}
operators, and decode CUDA graphs lifts geometric-mean decode throughput
($C{=}1$--$64$) from \code{P1} (66.9\% of SGLang) to feature-aligned \code{P3}
(95.7\% decode; 99.3\% prefill without SGLang's 74 prefill graphs), reaching
near-parity before RSI. Second, from \code{P3}, ${\sim}75$ live
updates add fused skinny GEMMs (\code{R1}), whole-step graphs with 0.5\,ms
frontend polling (\code{R2}), and TMA kernels with batched KV scatters
(\code{R3}).  During kernel autotuning, startup self-checks block 12
warp-specialized kernels that silently corrupt graph outputs
(\S\ref{sec:eval_safety}), while valid candidates lift \code{R9} to 104.5\%.

Even on one GPU, where SGLang 0.5.23 combines
FlashInfer~\cite{ye2025flashinfer}, fused Triton GDN kernels, one-step
overlap, and CUDA graphs, leaving narrow headroom, \code{R9} still outperforms
SGLang across three workloads (Figures~\ref{fig:eval_qwen38}b--d). In HTTP decode ($C{=}1$--$64$,
Figure~\ref{fig:eval_qwen38}b), \code{R9} beats \code{P3} and SGLang at every
point, leading SGLang by 7.1\%--7.7\% at $C{=}8$--$16$ ($3{,}832$\,tok/s peak).
On 3K shared prefixes ($C{=}1$--$8$, Figure~\ref{fig:eval_qwen38}c), joint KV
and GDN radix snapshots cut median TTFT by $1.6\times$--$3.0\times$ vs.\ cached
SGLang. Under EAGLE/MTP~\cite{li2024eagle,deepseek2024v3} ($C{=}1$--$8$,
Figure~\ref{fig:eval_qwen38}d), fused state-commit kernels and verify/draft
graphs lift throughput 6.4\%--10.8\% over SGLang MTP at matched acceptance.

\begin{figure*}[t]
  \centering
  \includegraphics[width=\textwidth]{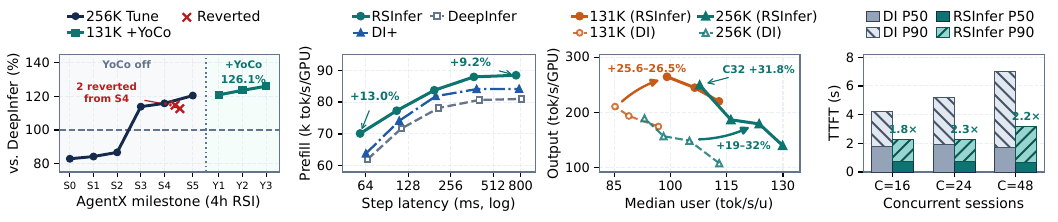}
  \caption{4-GPU (\texttt{DP4+EP4}) \texttt{DS4.1} vs.\ DeepInfer and \texttt{DI+}. (a) RSI trajectory (\texttt{S0--S5} on 256K, \texttt{Y1--Y3} on 131K \texttt{+YoCo}). (b) 131K prefill across 4K--64K budgets (58--809\,ms step latency, with kernel-agent optimization). (c) AgentX 131K/256K throughput--interactivity frontiers (up-right is better). (d) AgentX 131K P50/P90 TTFT.}
  \label{fig:eval_ds1017}
\end{figure*}

\paragraph{Eliminating multi-rank barrier stalls (\code{DS4.1}, 4 GPUs,
DP4+EP4).} In 4\,h, cross-layer co-design lifts \rsinfer{} from 82.9\%
(\code{S0}) to 126.1\% (\code{Y3}) of DeepInfer's AgentX~\cite{semianalysis2026agentx}
throughput (Figure~\ref{fig:eval_ds1017}a).
\code{S0} lags because uncoordinated DP prefill chunks stall decoding peers at
per-layer EP barriers. On the 256K tuning split, live updates add cross-domain
prefill/occupancy pacing and idle-rank graphs, fuse NVLink Engram
fetches~\cite{cheng2026engram} into EP4 (\code{S3}, 86.7\% to 113.9\%), and
revert two regressive \code{S4} trials. On the 131K split, tail compaction
(\code{+YoCo})~\cite{sun2024yoco} with inline radix snapshots cuts host
inter-step idle time from 10.3\,ms to $4.4\,\mu$s, and a vocab-parallel head
plus multi-stream decode overlap reach 126.1\% (\code{Y3}). Deep prefill
operator optimization via an asynchronous kernel agent also adds five prefill
kernels ($+3.2\%$--$4.4\%$ at 32K--64K, Figure~\ref{fig:eval_ds1017}b).

In 131K prefill across 4K--64K budgets (58--809\,ms step latency,
Figure~\ref{fig:eval_ds1017}b), \rsinfer{} beats DeepInfer by
7.2\%--13.0\% and local-Engram \code{DI+} by 2.3\%--9.9\%. On held-out AgentX
traces (77\%--79\% prefix reuse, excluding all 85 tuning sessions), \rsinfer{}
keeps 256/256 bit-exact greedy parity with prefix-cached DeepInfer.
Figure~\ref{fig:eval_ds1017}c plots the \emph{throughput--interactivity
frontier} across concurrency: the x-axis measures user interactivity (median
tok/s/user, i.e., $1/\text{TPOT}$; rightward is faster) and the y-axis measures
per-GPU output throughput (upward is higher), so up-and-right advances the
frontier. On the 131K validation split (328 requests, $C{=}16$--$48$),
\rsinfer{} shifts this frontier up-and-right with 25.6\%--26.5\% higher
throughput, cutting P50 and P90 TTFT by $2.3\times$--$2.6\times$ and
$1.8\times$--$2.3\times$ (Figure~\ref{fig:eval_ds1017}d). Without retuning, it shifts
the unseen 256K holdout frontier by 19.0\%--31.8\% in throughput with
$1.7\times$--$4.1\times$ lower median TTFT.

\begin{figure*}[t]
  \centering
  \includegraphics[width=\textwidth]{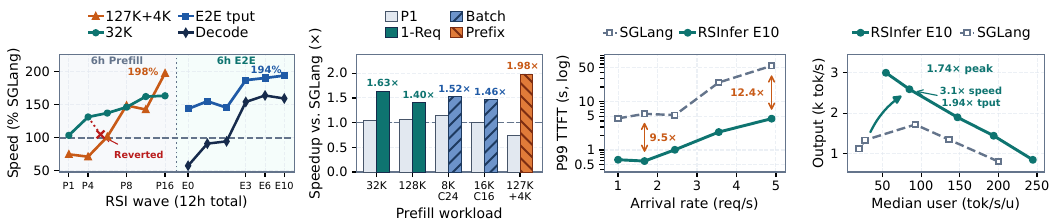}
  \caption{4-GPU (\texttt{TP4+EP4}) \texttt{MiMo2.6} vs.\ SGLang (DFLASH + HiCache L2). 
  (a) Unattended 12\,h RSI across 6\,h prefill (\texttt{P1--P16}) and 6\,h colocated (\texttt{E0--E10}) phases. (b) Phase-1 prefill speedups (\texttt{P16} vs.\ \texttt{P1}). (c) Colocated 100K/1K P99 TTFT (1.0--4.9\,req/s). (d) Throughput--interactivity frontier (up-right is better).}
  \label{fig:eval_mimo26}
\end{figure*}

\paragraph{Sustaining 12\,h unattended evolution (\code{MiMo2.6}, 4 GPUs,
TP4+EP4).} Across two 6\,h unattended campaigns (26 waves,
Figure~\ref{fig:eval_mimo26}a), \rsinfer{} evolves 1.0T-parameter
\code{MiMo2.6}~\cite{mimo2026mimov26}---matched with production SGLang on
5-layer DFLASH~\cite{chen2026dflash} and 110\,GiB/rank host L2
caching~\cite{sglang2025hicache}---to nearly $2\times$ SGLang's prefill and
colocated throughput. After the initial boot (550\,GiB checkpoint), updates
commit in 1.5--2.4\,s except two full engine restarts when persisting host
tokenizer threads and expanding static SWA slots. In Phase~1 (6\,h prefill,
\code{P1--P16}), mega-fused AllReduce-norm-quantization
Triton~\cite{tillet2019triton} kernels pair on the host with GIL-free SIMD L2
copies and prefix-chunk tokenizer caching ($10.2\times$ faster tokenization),
lifting 127K+4K prefill from 74.8\% to 198\% of SGLang while reverting a $-24\%$
split-MoE regression. In Phase~2 (6\,h, \code{E0--E10}) on colocated 100K/1K
Poisson traffic (90\%--95\% prefix hits), fusing the 5-layer DFLASH loop into
one CUDA graph and resolving live-only SM103 cliffs---an AllReduce
\code{oneshot} cliff ($-7.7$\,ms/step) and offline-tuned MoE tactics that
regressed $+5.1$\,ms/step inside graphs---lifts median decode speed from 57.5\%
to 159.3\% at 2.4\,req/s and output throughput from 143.5\% to 194\% at
3.6\,req/s.

With greedy parity and exact needle recall, \code{P16} beats SGLang by
36\%--98\% across all 10 Phase-1 prefill benchmarks ($1.63\times$ on 32K
uncached, $1.46\times$--$1.52\times$ on 8K--16K batched, $1.98\times$ at
211.4\,ms on 127K+4K cached; Figure~\ref{fig:eval_mimo26}b). Across
1.0--4.9\,req/s colocated traffic, \code{E10} cuts P99 TTFT by
$5.2\times$--$12.4\times$, from 4.50--55.12\,s to 0.59--4.45\,s
(Figure~\ref{fig:eval_mimo26}c). On the throughput--interactivity frontier
(Figure~\ref{fig:eval_mimo26}d), SGLang peaks at 2.4\,req/s ($1{,}721$\,tok/s)
before hooking down-and-left under queueing, whereas \code{E10} climbs
to $2{,}997$\,tok/s at 98.5\% GPU utilization ($1.74\times$ peak,
$2.67\times$ at 4.9\,req/s) with $1.22\times$--$3.11\times$ higher
interactivity.

\subsection{Update Latency and Runtime Overhead}
\label{sec:eval_reload}

\begin{figure}[t]
  \centering
  \includegraphics[width=0.7\columnwidth]{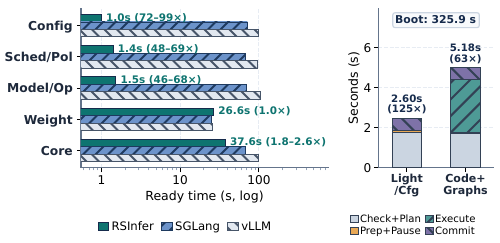}
  \caption{Update agility and phase cost. (a) 1-GPU ready time on \texttt{Qwen3.8} 
  across five representative classes (of 20 scenarios) vs.\ warm SGLang and vLLM 
  restarts (no CUDA graphs). (b) Phase and total medians across 95 live 4-GPU
  \texttt{DS4.1} reloads vs.\ the initial 325.9\,s warm-disk boot.}
  \label{fig:eval_overhead}
\end{figure}

\paragraph{Single-GPU updates finish in 1.0--2.2\,s.} Across 20 code,
configuration, and weight-update scenarios on idle-wave 1-GPU \code{Qwen3.8}
(five representative classes in Figure~\ref{fig:eval_overhead}a), we measure
wall-clock ready time from \code{apply} to \code{committed} over five trials
against warm-cache SGLang 0.5.23 and vLLM 0.26.0 (with CUDA graphs disabled for
their fastest warm restart), with 300/300 bit-exact
post-update outputs. Live configuration toggles (rung \code{r1}, \S\ref{sec:design_bindings}) commit in 1.00\,s
without draining requests (up to $72\times$--$99\times$ faster). Across all code
and configuration edits---spanning \code{r1}--\code{r3} scheduler, model,
kernel, and frontend/tokenizer reloads---updates finish in 1.00--2.22\,s,
$32\times$--$72\times$ faster than SGLang and $44\times$--$99\times$ faster than
vLLM. Disk weight refit (\code{r4}, 55.6\,GiB) takes 26.6\,s, matching baseline
weight-reload RPCs, while a full framework-core restart (\code{r6}) takes
37.6\,s ($1.8\times$--$2.6\times$ faster).

\paragraph{Five-second 4-GPU reloads save hours per campaign.}
Figure~\ref{fig:eval_overhead}b breaks down the 95 live updates from the 4-GPU
\code{DS4.1} campaign, which
needed zero restarts or weight reloads after its initial 325.9\,s warm-disk
boot. Light configuration and non-graph reloads (\code{r1}--\code{r2}) finish in
a 2.60\,s median ($125\times$ faster than that initial boot), dominated by
1.76\,s of AST checks and planning. Full worker reloads (\code{r3}) that
recapture all 16 CUDA graph buckets across four GPUs finish in a 5.18\,s median
($63\times$ faster), including 2.64\,s for graph recapture, while holding the
idle-wave commit/resume rank barrier to ${\sim}10$\,ms. Across the 4.2\,h
campaign, all updates take 10.7\,min total, saving 6.7\,h over SGLang's modeled
warm restarts and 11.0\,h over cold+JIT restarts
(Figure~\ref{fig:bg_coldstart}b).

\paragraph{Microkernel isolation adds negligible cost.} Steady-state
serving pays virtually no runtime tax for live mutability. Across 200{,}000
iterations of a host microbenchmark, synchronous microkernel dispatch
($0.50\,\mu$s) and non-blocking control-channel polling ($2.91\,\mu$s) total
$3.41\,\mu$s per step---under 0.07\% of a 5--50\,ms GPU decode step. Under
one-step overlap scheduling, this host work hides behind GPU execution, leaving
only $3.0$--$4.4\,\mu$s of inter-step GPU idle time.

\subsection{Update Safety and Trial Accountability}
\label{sec:eval_safety}
\label{sec:lessons}

\begin{table}[t]
  \centering
  \caption{Resolution of the RSI failure cases from Table~\ref{tab:gpu_failure_modes}.}
  \label{tab:bug_taxonomy}
  \footnotesize
  \setlength{\tabcolsep}{5pt}
  \renewcommand{\arraystretch}{1.2}
  \begin{tabular}{@{} >{\raggedright\arraybackslash}p{5cm} >{\raggedright\arraybackslash}p{11.2cm} @{}}
    \toprule
    \textbf{Failure (Table~\ref{tab:gpu_failure_modes})} & \textbf{\rsinfer{} Mechanism \& Verified Outcome} \\
    \midrule
    \multicolumn{2}{@{}l}{\textbf{Safety (R2)}} \\
    \addlinespace[1.5pt]
    Undeclared state, stale graphs, \& \texttt{.pyc} races & AST checks block illegal imports/globals (0\,ms pause); planner + $O(1)$ guard invalidate graphs; hashed snapshots avoid \texttt{.pyc} races; logits checks catch 76.2\% cuBLAS clear (0 stale replays). \\
    \addlinespace[2pt]
    Unsynced rank reloads, hangs, \& expert skew & Epoch-aligned 2PC (4{,}743 TLC states, 17/17 mutants, 59 replay tests; 4 race bugs fixed); state units persist expert maps; sticky CUDA traps fail closed (\code{recovery\_required}). \\
    \midrule
    \multicolumn{2}{@{}l}{\textbf{Accountability (R3)}} \\
    \addlinespace[1.5pt]
    Graph pool leaks \& rollback OOMs & Destroying graphs before pools, breaking method cycles, and flushing the allocator yield 0\,GiB leak (vs.\ 1.36\,GiB/reload) and clean rollbacks at 85\% HBM. \\
    \addlinespace[2pt]
    Warm-state bias \& masked cold defects & Canonical identity + cold verifier (5 batch-invariant gates) catch warm-masked bugs (0/355) and radix/GDN mutants. \\
    \bottomrule
  \end{tabular}
\end{table}

\paragraph{Guards block silent corruption and rank divergence (R2).} Beyond our
bounded TLA+~\cite{lamport2002specifying} models and 59 trace-replay tests
(\S\ref{sec:design_bindings}), we validate R2 (\S\ref{sec:bg_requirements};
Table~\ref{tab:bug_taxonomy}, top) through over 630 automated tests (235
framework fault-injection, 67 GPU defect-planting), and the live campaigns in
\S\ref{sec:eval_e2e}. Framework tests inject mid-transaction exceptions, delayed
or duplicate 2PC RPCs, and rank CUDA traps, confirming reverse-topological undo
and fail-closed \code{recovery\_required} transitions. On the GPU path,
replay-guard spies and startup logits checks catch every sabotaged mutant that
omits $O(1)$ catalog guards, falls back silently to eager
mode~\cite{deng2026infradev}, or clears shared cuBLAS workspaces. During live
RSI, static AST and manifest checks rejected an illegal import and mutable
global in 1.58\,s on \code{DS4.1} and twice blocked mutable module state on
\code{MiMo2.6} without pausing workers. Startup graph checks on
\code{Qwen3.8} blocked 12 kernels with ${\sim}1\%$ silent error.

\paragraph{Versioned reverts and cold checks enforce accountability (R3).}
Stress tests and live campaigns confirm R3 across state versioning, HBM
reclamation, and cold-start validation (Table~\ref{tab:bug_taxonomy}, bottom).
Ordered graph-before-pool teardown and allocator flushes sustain high-HBM pool
rollbacks without leaks. In live RSI, evaluation gates reverted every
regression---including a 0.72\,s \code{MiMo2.6} tokenizer rollback---to its
canonical state identity with zero HBM residue. Finally, five batch-invariant
reference gates~\cite{he2025nondeterminism} (\S\ref{sec:design_identity}) catch
all planted radix and GDN checkpoint mutants, and the cold verifier caught a
\code{Qwen3.8} edit that passed warm reloads on pre-populated buffers yet failed
all 355 cold graph replays.

\subsection{Contract Generality and Core Stability}
\label{sec:eval_expressiveness}
\label{sec:evolution}

\paragraph{Schema-open contracts reuse shared serving units.} Across the three
models in Table~\ref{tab:eval_setup}, \rsinfer{} reuses 24 of its 50 reloadable
units (\S\ref{sec:impl}) unchanged at their initial (\code{@1}) contract
versions, spanning control, frontend, scheduler, radix-ledger, paged-KV,
communicator, and graph-compiler roles. Model-specific code stays isolated to
6--12 layer, kernel, and state units per family. All three schema-open designs
(\S\ref{sec:design_units}) generalize without API edits: byte-layout paged and
slot pools store GDN states, compressed FP8 MLA
latents~\cite{micikevicius2022fp8}, SWA rings, expert maps, and host L2 tiers;
extensible step records carry EAGLE/MTP and DFLASH metadata; and domain-indexed
batches span TP1, DP4+EP4, and TP4+EP4.

\paragraph{All bring-ups and RSI required one framework-core edit.} A full
git-history audit from initial 1-GPU \code{Qwen3.8} bring-up through 4-GPU
\code{DS4.1} and \code{MiMo2.6} confirms only one core edit. Scaling from one
GPU to 4-GPU \code{DS4.1} required a $+19/{-}13$-line fix in
\code{coordinator.py} to spawn multi-rank workers concurrently rather than
sequentially, preventing collective rendezvous deadlocks on rank~0. Porting
\code{MiMo2.6}, which expresses orthogonal TP/DP/EP subgroups inside the
reloadable communicator state unit, and all RSI waves across the three models
touched zero core lines.

\section{Limitations and Related Work}
\label{sec:limitations}
\label{sec:related}

\paragraph{Limitations.}
\rsinfer{} targets closed-loop RSI on cooperative, single-node deployments
rather than hitless, sandboxed, or cluster-scale serving. Updates above rungs
\code{r0}--\code{r1} drain in-flight requests (\S\ref{sec:design_bindings}).
Topology or loaded native-extension edits restart role processes (\code{r5}),
whereas microkernel edits (\code{r6}) and new or resized persistent state
outside declared state unit actions (\S\ref{sec:eval_e2e}) restart the engine.
Static AST checks catch accidental coupling by cooperative agents, not
adversarial code or out-of-bounds GPU writes in the shared CUDA context. Silent
HBM corruption relies on startup and cold-verifier checks
(\S\ref{sec:design_identity}, \S\ref{sec:eval_safety}), which need spare GPUs or
milestone time-sharing. In multi-GPU collectives, an unrecoverable CUDA trap or
OOM on one rank leaves peers blocked at the hardware barrier, so the coordinator
fails closed into \code{recovery\_required} and requires a communication-group
restart. Our POSIX shared-memory plane (\S\ref{sec:impl}) covers
single nodes; multi-node EP and disaggregation are future work.

\paragraph{LLM serving engines and continual compilation.}
Existing serving engines and GPU compilers optimize static throughput, whereas
\rsinfer{} makes the serving stack live-mutable. Systems such as
Orca~\cite{yu2022orca}, vLLM~\cite{kwon2023vllm},
SGLang~\cite{zheng2024sglang,sglang2025hicache}, and
DeepInfer~\cite{deepinfer2026}---alongside chunked and disaggregated
designs~\cite{agrawal2024sarathi,zhong2024distserve,qin2025mooncake} and kernel
or megakernel
compilers~\cite{tillet2019triton,ye2025flashinfer,spector2024thunderkittens,wang2025tilelang,deepseek2024v3,zhao2025insights,deepseek2025flashmla,cheng2025mpk}---tie
code lifetime to resident GPU state, forcing restarts on edits
(\S\ref{sec:bg_failures}). Closest to us, Together
Compiler~\cite{abhyankar2026together} keeps an engine alive across continual
kernel builds behind fixed operator signatures, whereas \rsinfer{} updates
schedulers, caches, model wiring, and multi-rank state in place via checked
bindings and cold verification.

\paragraph{Agent-driven systems optimization.}
\rsinfer{} complements outer-loop coding and kernel agents
(\S\ref{sec:eval_ds1017}) by turning full-stack trials into second-scale,
cold-verified updates. Offline
benchmarks~\cite{ouyang2025kernelbench,xing2026flashinferbench} and kernel
agents~\cite{lange2025aicuda,baronio2025kevin,novikov2025alphaevolve} tune single operators on fixed shapes, missing live
interactions with CUDA graphs, scheduling, and state pools. Full-stack
frameworks such as ADRS~\cite{cheng2025adrs}, SEIS~\cite{seis2026}, and
InfraDev~\cite{deng2026infradev} evolve serving policies and code, but remain
bottlenecked by restarts, warm-state drift, and silent multi-GPU regressions
that \rsinfer{} addresses with in-process transactions and cold-start gates.

\paragraph{Dynamic software updating and fault recovery.}
Classical DSU, microreboots, and 2PC do
not model GPU hardware bindings or lockstep collectives (\S\ref{sec:bg_dsu}). C
and OS live updaters, from Ginseng and Ksplice to
Kitsune~\cite{neamtiu2006ginseng,chen2007polus,arnold2009ksplice,makris2009upstare,hayden2012kitsune},
redirect CPU pointers or migrate host heaps at per-process quiescent points,
while managed runtimes~\cite{armstrong2007erlang,cordis2024} and
Microreboot~\cite{candea2004microreboot} swap modules or restart processes
around externalized host state. None tracks pointers or kernels baked into
CUDA graphs, and one-round 2PC~\cite{gray2006consensus}
lets early ranks enter collectives before peers commit. \rsinfer{} adds
typed GPU bindings and a TLA+-verified~\cite{lamport2002specifying}
two-round commit/resume barrier (\S\ref{sec:design_bindings}).

\section{Conclusion}
\label{sec:conclusion}

Closed-loop RSI must mutate a live multi-GPU serving engine in seconds without
restarts, silent GPU corruption, or residual-state drift. We present
\rsinfer{}, an LLM serving engine that isolates resident state units from
reloadable logic units atop a domain-agnostic microkernel, derives epoch-aligned
multi-rank transactions from typed GPU bindings, and cold-verifies versioned
milestones. Code and configuration edits commit in 1.00--2.22\,s on one SM100
GPU ($32\times$--$99\times$ faster than warm SGLang and vLLM restarts) and in a
5.18\,s median for 4-GPU graph reloads. Across three models and one
framework-core edit, 4--12\,h autonomous RSI campaigns evolve \rsinfer{} past
prefix-cached DeepInfer and SGLang, reaching 19.0\%--31.8\% higher output
throughput on unseen 256K AgentX traces and $1.74\times$ higher peak throughput
on colocated 1.0T MoE traffic. Explicit state ownership, hardware bindings, and
state identity thus make GPU serving live-mutable without sacrificing
steady-state speed.

\section*{Acknowledgments}
We thank Huanyi Liu for his contributions to HiCache and prefill--decode (PD) disaggregation in our open-source repository on GitHub. We also thank our colleagues Meng Zhang, Chenguang Fang, Weigao Chen, Zixuan Wang, Tao Li, Mingyu Zhang, Daocheng Ying, Le Chen, Guodong Yang, Wenyuan Yu, and Liping Zhang for their valuable feedback, discussions, and support throughout this work.

\appendix
\setcounter{table}{0}
\setcounter{figure}{0}
\renewcommand{\thetable}{S\arabic{table}}
\renewcommand{\thefigure}{S\arabic{figure}}

\section{Unit Inventory, Framework-Core Boundary, and Action Ladder}
\label{app:units}

\paragraph{Restart-only framework core (\code{engine/framework.toml}).}
Exactly 15 packages sit in the restart-only framework core (${\sim}10.1\text{k}$ lines of Python): \code{core} (root), \code{core.common}, \code{core.context}, \code{core.ipc}, \code{core.nodeagent}, \code{core.supervisor}, \code{core.change}, \code{core.control}, \code{unit}, \code{unit.runtime}, \code{platforms} (root), and \code{platforms.\{base,fake,torch\_eager,cuda\_graph\}}. Root entries (\code{exact = ["core", "unit", "platforms"]}) match non-recursively so child unit packages (e.g., \code{core.sched}, \code{core.state.*}) remain hot-reloadable; modifying any file inside the 15 framework-core packages triggers Rung~\code{r6} (\code{escalate.restart\_engine}).

\paragraph{Complete reloadable unit inventory.}
Table~\ref{tab:supp_unit_catalog} summarizes the 50 manifest-declared reloadable units ($38$ \code{logic} units and $12$ \code{state} units, ${\sim}54.5\text{k}$ lines) across the three main evaluated models (\code{Qwen3.8}, \code{DS4.1}, \code{MiMo2.6}) and host L2 caching. Across all model families, $24$ shared units across \code{control}, \code{frontend}, \code{sched}, and \code{worker} reuse their initial \code{@1} service contracts unchanged, while model-specific layers, kernels, and state pools remain isolated to $6$--$12$ units per family.

\begin{table}[htbp]
  \centering
  \caption{Inventory of the 50 manifest-declared reloadable units ($38$ \texttt{logic}, $12$ \texttt{state}) in \rsinfer{} (\texttt{unit.toml}), separating the 24 shared unchanged \texttt{@1} infrastructure units from model- and feature-specific units.}
  \label{tab:supp_unit_catalog}
  {\renewcommand{\arraystretch}{0.88}%
  \resizebox{\textwidth}{!}{%
  \begin{tabular}{llll>{\raggedright\arraybackslash}p{8.2cm}}
    \toprule
    \textbf{Role / Scope} & \textbf{Unit ID(s)} & \textbf{Kind} & \textbf{Provided Service(s)} & \textbf{Primary Responsibility \& Capabilities} \\
    \midrule
    \multirow{4}{*}{\shortstack[l]{\texttt{control}\\(Shared, 4)}}
    & \code{core.identity} & logic & \code{ctrl.identity@1} & Canonical sorted-msgpack SHA-256 \code{Identity} \\
    & \code{core.manifest} & logic & \code{ctrl.manifest@1} & Pure-AST/TOML static checks (imports, globals, captures) \\
    & \code{core.deps} & logic & \code{ctrl.deps@1} & Binding-driven Action Ladder planner (\code{r0}--\code{r6}) \\
    & \code{core.api} & logic & \code{ctrl.api@1} & Control RPC server (\code{check}, \code{apply}, \code{logs}) \\
    \midrule
    \multirow{3}{*}{\shortstack[l]{\texttt{frontend}\\(Shared, 3)}}
    & \code{frontend.http} & logic & \code{frontend.http@1} & OpenAI HTTP/SSE gateway + empty-apply \code{Gate} (\code{drain}) \\
    & \code{frontend.tokenizer} & logic & \code{frontend.tokenizer@1} & Tokenization, prefix-chunk cache \& chat templates \\
    & \code{frontend.detok} & logic & \code{frontend.detok@1} & Incremental streaming UTF-8 detokenizer \\
    \midrule
    \multirow{4}{*}{\shortstack[l]{\texttt{sched}\\(Shared, 5)}}
    & \code{core.sched} & logic & \code{proc.loop@1}, \code{status@1} & Multi-domain epoch loop, 1-step overlap, \code{drain} \\
    & \code{policies.\{fcfs,prefill\_first\}} & logic & \code{policy.\{order,compose\}@1} & Pluggable request ordering \& chunked batching \\
    & \code{sched.reqs} & \textbf{state} & \code{sched.reqs@1} & Active/waiting request state table \\
    & \code{core.state.alloc} & \textbf{state} & \code{ledger@1}, \code{domains@1} & Joint Radix prefix tree + packed \code{int64} cursors \\
    \midrule
    \multirow{7}{*}{\shortstack[l]{\texttt{worker}\\(Shared, 12)}}
    & \code{core.worker} & logic & \code{proc.loop@1} & Synchronous step reader, \code{Resync}, \code{Capacity} \\
    & \code{core.plan} & logic & \code{plan@1} & Decode/speculative/idle CUDA Graph capture \& $O(1)$ guard \\
    & \code{executors.pytorch} & logic & \code{executor@1} & Step submission, EAGLE/MTP/DFLASH loop, DMA rings \\
    & \code{core.kernels}, \code{kernels.reference} & logic & \code{kernels.catalog@1} & Definition/Solution registry + batch-invariant ref ops \\
    & \code{layers.\{embedding,sampler\}} & logic & \code{layers.\{emb,sampler\}@1} & Vocab embedding \& top-$k$/top-$p$/greedy sampling \\
    & \code{core.state.\{holder,weights\}} & \textbf{state} & \code{state.\{holder,weights\}@1} & HBM budget (\code{sleep}) \& safetensors (\code{refit}) \\
    & \code{state.kv\_paged}, \code{worker.\{batch,comm\}} & \textbf{state} & \code{kv.paged@1}, \code{batch@1}, \code{comm.group@1} & Byte-layout KV pool, persistent batch, \code{gloo}/\code{NCCL} subgroups \\
    \midrule
    \multirow{4}{*}{\shortstack[l]{\texttt{worker}\\(\texttt{Qwen3.8}, 12)}}
    & \code{models.qwen38} & logic & \code{model@1} & 64L hybrid GDN+GQA forward \& MTP draft head \\
    & \code{layers.\{attn,gdn,norm,rope,act,lin\}} & logic & \code{layers.*@1} (6 units) & Paged GQA \& GDN backends, RoPE, RMSNorm, SwiGLU \\
    & \code{kernels.\{triton,flashinfer,cuda,tg\}} & logic & \emph{catalog registrations} & Triton GDN, FlashInfer, C++ \code{[unit] build} KV store \\
    & \code{state.gdn\_slots} & \textbf{state} & \code{state.gdn.slots@1} & Per-sequence FP32 recurrent + BF16 conv \code{MambaPool} \\
    \midrule
    \multirow{5}{*}{\shortstack[l]{\texttt{worker}\\(\texttt{DS4.1}, 8)}}
    & \code{models.dsv4}, \code{layers.dsv4} & logic & \code{model@1}, \code{dsv4@1} & 40L HC, Producer/Consumer MLA, YoCo, MoE, Engram \\
    & \code{kernels.\{dsv4,tilelang,deepinfer\}} & logic & \emph{catalog registrations} & Batch-invariant ref, TileLang, SM100 \code{mega}/NVLink \\
    & \code{policies.eplb} & logic & \code{policy.rebalance@1} & 2-pass greedy expert replication \& placement policy \\
    & \code{state.swa\_slots} & \textbf{state} & \code{state.swa.slots@1} & 40L SWA ring + compressor tail + \code{slot\_copy.cu} \\
    & \code{state.expert\_placement} & \textbf{state} & \code{expert.placement@1} & Online EPLB slot maps, token counters \& weight moves \\
    \midrule
    \multirow{3}{*}{\shortstack[l]{\texttt{sched/worker}\\(\texttt{MiMo2.6} +\\HiCache, 6)}}
    & \code{models.mimo26}, \code{layers.mimo26} & logic & \code{model@1}, \code{mimo26@1} & 70L hybrid full/SWA (sink biases), MXFP4 MoE, 5L DFLASH \\
    & \code{kernels.mimo26}, \code{state.host\_cache\_ledger} & logic & \emph{catalog}, \code{ledger.tier@1} & Mega-fused AllReduce-norm-quant Triton ops \& L2 tier-policy ledger (logic) \\
    & \code{state.host\_cache}, \code{state.mimo\_swa} & \textbf{state} & \code{state.host\_cache@1}, \code{swa@1} & 110\,GiB/rank SIMD host L2 cache \& SWA ring slots \\
    \bottomrule
  \end{tabular}%
  }}%
\end{table}

\paragraph{Action Ladder derivation matrix (\code{r0}--\code{r6}).}
Table~\ref{tab:supp_ladder} details how \code{core.deps/planner.py} deterministically maps every combination of \code{ChangeSet} deltas and tracked hardware-binding modes (\code{live}, \code{by-addr}, \code{by-val}) onto Rungs~\code{r0}--\code{r6}. Whenever static analysis cannot prove a narrower scope, the planner conservatively escalates upward and records the exact cause in \code{ActionPlan.notes}.

\begin{table}[htbp]
  \centering
  \caption{Deterministic Action Ladder derivation (\texttt{core.deps/planner.py}) from \texttt{ChangeSet} deltas and tracked hardware bindings.}
  \label{tab:supp_ladder}
  \footnotesize
  \setlength{\tabcolsep}{5pt}
  \resizebox{\textwidth}{!}{%
  \begin{tabular}{lll>{\raggedright\arraybackslash}p{9.2cm}}
    \toprule
    \textbf{Rung} & \textbf{Action Name} & \textbf{Drain?} & \textbf{Triggering Condition (\texttt{ChangeSet} $\times$ Hardware Binding)} \\
    \midrule
    \code{r0} & No-op / Sliced Stage & No & Unused file/config edit, or brand-new unit importing no changed module \\
    \code{r1} & Live Config Hook & \textbf{No} & Only \code{binding = "live"} keys changed and all readers registered \code{on\_config} \\
    \code{r2} & In-Place Unit Reload & Yes & Logic-unit Python source, \code{unit.toml}, or unhooked/\code{startup} config changed (rebuilds drained pool units in place; weights stay resident) \\
    \code{r3} & Derived Artifact Rebuild & Yes & Upstream \code{by-val} kernel \code{Solution}, \code{plan}-bound key, or \code{by-addr} \code{generation} changed \\
    \code{r4} & State Unit Action & Yes & Explicit state mutation (\code{refit}, pool growth, EPLB \code{relocate}) at preserved virtual address \\
    \code{r5} & Role Process Restart & Yes & Native \code{.so}/\code{.pyd} modified or \code{Topology} (GPU placement, env, platform) changed \\
    \code{r6} & Engine Restart Escalation & Refused & Any module in \code{engine/framework.toml} modified (\code{escalate.restart\_engine}) \\
    \bottomrule
  \end{tabular}%
  }
\end{table}

\section{Cross-Model Porting Details and Live-Engine Workflows}
\label{app:models}

Table~\ref{tab:supp_models} compares all four frontier LLM families brought up and evolved inside \rsinfer{}---the three primary evaluation models (\code{Qwen3.8}, \code{DS4.1}, \code{MiMo2.6}) plus a fourth single-GPU model (\code{GLM-5.3-Flash}, evaluated in Appendix~\ref{app:glm53}). Across all four radically different architectures, quantization schemes, attention layouts, and parallelism topologies, only a single $+19/{-}13$-line framework-core edit in \code{coordinator.py} (grouping multi-rank process spawns via \code{asyncio.gather} to avoid rank-0 collective rendezvous deadlock) was ever required.

\begin{table}[htbp]
  \centering
  \caption{Cross-generation architectural expressiveness across four frontier LLM families on unchanged \rsinfer{} unit contracts (\texttt{model@1}, \texttt{state.*}, \texttt{ledger.domains@1}, \texttt{plan@1}). Only one framework-core edit ($+19/{-}13$ LoC) was required across all four bring-ups and every RSI wave.}
  \label{tab:supp_models}
  \footnotesize
  \setlength{\tabcolsep}{4pt}
  \resizebox{\textwidth}{!}{%
  \begin{tabular}{lllll}
    \toprule
    \textbf{Dimension} & \textbf{\texttt{Qwen3.8}} & \textbf{\texttt{DS4.1}} & \textbf{\texttt{MiMo2.6}} & \textbf{\texttt{GLM-5.3-Flash} (App.~\ref{app:glm53})} \\
    \midrule
    \textbf{Scale \& Ckpt} & 27B (55.6\,GiB BF16), 64L & 552B+196B (475.2\,GiB FP8/NVFP4), 40L & 1.0T (550\,GiB FP8/MXFP4), 70L & 320B (190\,GiB NVFP4) \\
    \textbf{Hardware / Par.} & 1$\times$SM100 (\code{TP1}) & 4$\times$SM100 (\code{DP4+EP4}) & 4$\times$SM103 (\code{TP4+EP4}) & 1$\times$SM103 (\code{TP1}, 268\,GB) \\
    \textbf{Residual Stream} & Single stream & 4-stream shifted HC + Sinkhorn & Single stream & Single stream \\
    \textbf{Attention} & 48 GDN linear + 16 GQA & SWA (128) + Top-512 MLA + YoCo & Hybrid full + SWA (sink biases) & Hybrid linear--sparse attention \\
    \textbf{FFN / MoE} & Dense SwiGLU & 384+32 NVFP4 MoE (top-6) + 1 shared & FP8/MXFP4 routed MoE & NVFP4 routed MoE \\
    \textbf{Aux.\ Memory} & None & 2$\times$384M FP8 Engram (NVLink) & 110\,GiB/rank host L2 cache & None \\
    \textbf{Speculation} & EAGLE/MTP (3-step, draft 4) & None & 5-layer DFLASH (fused graph) & EAGLE (7 graph buckets) \\
    \textbf{State Units} & \code{kv\_paged}, \code{gdn\_slots} & \code{kv\_paged}, \code{swa\_slots}, \code{eplb} & \code{kv\_paged}, \code{mimo\_swa}, \code{host\_cache} & \code{kv\_paged}, slot pools \\
    \textbf{Core Edits} & Baseline (\code{framework.toml}) & \textbf{1 edit} (\code{coordinator.py}: $+19/{-}13$) & \textbf{0} & \textbf{0} \\
    \bottomrule
  \end{tabular}%
  }
\end{table}

\paragraph{\code{Qwen3.8} hybrid state and EAGLE/MTP.}
Interleaving 48 GatedDeltaNet (GDN) linear-attention layers~\cite{yang2025gated} with 16 full-attention GQA layers~\cite{ainslie2023gqa} (head dim 256, 248{,}320-token vocab) stresses serving state layouts on one GPU. \code{core.state.holder} partitions the $92.44$\,GiB budget at \code{mem\_fraction=0.80} into $48.71$\,GiB of 16-token KV pages (\code{state.kv\_paged}) and $43.73$\,GiB of per-sequence FP32 SSM + BF16 \code{conv1d} slots (\code{state.gdn\_slots}). \code{core.state.alloc} extends SGLang's Radix tree~\cite{zheng2024sglang} with an \code{extra\_buffer} protocol that snapshots intermediate GDN slots at chunk boundaries and jointly protects KV pages and GDN slots from eviction. For EAGLE/MTP~\cite{li2024eagle,deepseek2024v3}, \code{core.plan} coordinates three CUDA Graph families (\code{verify}, \code{draft}, \code{draft\_extend}), with a fused Triton~\cite{tillet2019triton} GDN state-scatter kernel committing accepted states in $0.63$\,ms at batch size 8.

\paragraph{\code{DS4.1} cross-layer MLA, NVLink Engram, and online EPLB.}
\code{DS4.1}~\cite{deepseek2026v41} spans 96{,}085 safetensors tensors ($475.2$\,GiB) and introduces five systems mechanisms within unchanged unit contracts:
\begin{enumerate}[label=\textbf{\arabic*.},itemsep=2pt,topsep=2pt]
  \item \emph{4-stream shifted hyper-connections:} Every sublayer mixes 4 parallel residual streams via 20-step FP32 Sinkhorn--Knopp normalization~\cite{zhu2025hyper,xie2025mhc}, fused on SM100 via \code{deep\_gemm.mega\_mhc}.
  \item \emph{Producer--Consumer sparse MLA + SWA + MXFP4 indexer:} Layers 0--19 act as Producers with ratio-2 softmax-pooled compression at layers 2, 8, and 14; Layer 20 feeds ratio-1 latents to all 20 Consumer layers (20--39). Alongside a fixed-size 128-token FP8 SWA ring (\code{state.swa\_slots}, $528$\,B/tok, bounded at $67.6$\,KiB/seq), each paged entry stores a 512-dim quantized KV latent ($288$\,B) and an MXFP4 indexer key ($68$\,B; $356$\,B/entry). Across the three ratio-2 Producer layers ($3{\times}0.5{\times}356{=}534$\,B/tok) and Layer 20 at ratio-1 ($356$\,B/tok), growing context requires only \textbf{890\,B/token} (${\sim}1.2\text{M}$ tokens/GiB).
  \item \emph{NVFP4 MoE ($268.9$\,GiB) + online EPLB:} Top-6 of 384 NVFP4 experts~\cite{nvidia2025nvfp4} plus 1 shared expert execute across 4 EP ranks via symmetric-memory \code{fp8\_fp4\_mega\_moe}. Online EPLB~\cite{zhao2025insights,deepseek2025eplb} separates mechanism (\code{state.expert\_placement}, $384+32=416$ physical slots) from policy (\code{policies.eplb}), cutting peak rank load imbalance from $1.697\times$ to \textbf{1.035$\times$} bit-exactly.
  \item \emph{NVLink symmetric-memory Engram ($188.8$\,GiB):} Two 384M-row FP8 Engram tables~\cite{cheng2026engram} ($47.2$\,GiB/GPU) before layers 1 and 14 replace loopback RDMA with a custom SM100 \code{torch.distributed.\_symmetric\_memory} kernel (\code{NvlinkEngram}), cutting 32K prefill fetch latency from $31.85$\,ms to \textbf{0.197\,ms} (\textbf{161.7$\times$}).
  \item \emph{YoCo replay and single-grid slot snapshots:} Under 131K--256K prefix reuse, restoring 40-layer SWA rings, partial compressor accumulators, and Engram 4-gram tails runs in a single-grid CUDA kernel (\code{slot\_copy.cu}), while Layer-20 query compaction~\cite{sun2024yoco} clips Consumer layers 21--39 to 140 tail tokens.
\end{enumerate}

\paragraph{In-situ live-engine probing (\code{\# PROBE}).}
Because \code{control apply -{}-source <scratch\_ws>} hot-swaps logic units in seconds while keeping weights live, agents debug directly inside the running engine via three idioms: (1) \emph{shadow numerical auditing}, resolving \code{reference.*} or \code{tilelang.*} alongside production kernels on live activations with cloned state slices; (2) \emph{step-window Kineto tracing}, triggering \code{torch.profiler} over $[N, N{+}20]$ on real traffic; and (3) \emph{live HBM leak forensics}, deduplicating \code{gc.get\_objects()} CUDA storages by \code{data\_ptr()} across reloads before restoring the baseline \code{Identity} (CI forbids \code{\# PROBE} markers in committed code). For expensive operators, the serving agent can also invoke a dedicated kernel agent for asynchronous operator optimization, continuing serving-level tuning in parallel and integrating candidate kernels back at the original call site where end-to-end throughput governs acceptance.

\section{Additional Autonomous RSI Case Study: 1-GPU \texttt{GLM-5.3-Flash} (SM103)}
\label{app:glm53}

To further test cross-architecture generality on a fourth model family and hardware platform, we ported and autonomously evolved 320B-parameter \code{GLM-5.3-Flash} ($190$\,GiB NVFP4 checkpoint, hybrid linear--sparse attention, NVFP4 MoE, EAGLE speculation) on a single 268\,GB NVIDIA SM103 GPU against frozen SGLang 0.5.23~\cite{zheng2024sglang} with native EAGLE speculation. Bringing up \code{GLM-5.3-Flash} and running all optimization waves required \textbf{zero framework-core edits}.

\begin{figure}[t]
  \centering
  \includegraphics[width=0.88\textwidth]{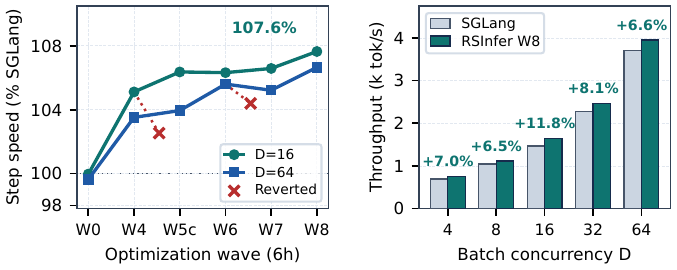}
  \caption{Additional 6\,h autonomous RSI case study on 1-GPU (SM103) \texttt{GLM-5.3-Flash} vs.\ frozen SGLang 0.5.23 with EAGLE speculation. (a) Step-speedup trajectory across optimization waves (\texttt{W0--W8}) at batch concurrency $D{=}16$ and $D{=}64$, showing two cleanly reverted regressive waves. (b) Final \texttt{W8} decode throughput across $D{=}4$--$64$ at matched EAGLE acceptance lengths.}
  \label{fig:supp_glm53}
\end{figure}

\paragraph{6\,h autonomous RSI campaign.}
Starting from Wave-0 (\code{W0}) parity with SGLang on 3K--11K real-codebase prompts with EAGLE speculative decoding, the coding agent executed 16 live updates across 8 optimization waves (\code{W0}--\code{W8}) over 6\,h with zero restarts and zero weight reloads (Figure~\ref{fig:supp_glm53}a). Python-level live updates committed and recaptured all seven CUDA graph buckets in 12--20\,s instead of 90--110\,s cold boots. During the campaign, the agent hot-patched a temporary routing-logits sampler to calibrate MoE kernel tactics on live traffic and removed it cleanly afterward. Static manifest checks blocked one candidate that introduced a module-level mutable dictionary before touching the GPU, and evaluation gates cleanly reverted two regressive waves (\code{W5b} at $+0.62$\,ms over \code{W4} on $D{=}16$, and \code{W7v1} at $+0.47$\,ms over \code{W6} on $D{=}64$) in ${\sim}20$\,s each with zero HBM leaks. The winning cross-layer optimizations combined asynchronous state-commit streams, speculative \code{draft\_extend} pruning, shared multi-token index scoring (cutting indexer KV reads by $3\times$), and full-chain hardware launch overlap.

\paragraph{End-to-end throughput results.}
Table~\ref{tab:supp_glm53} reports exact wave-by-wave step latencies and final \code{W8} throughput across batch sizes $D{=}4$--$64$ (Figure~\ref{fig:supp_glm53}b). At \code{W8}, step speed reaches \textbf{107.6\%} of SGLang at $D{=}16$ ($24.06$ vs.\ $25.90$\,ms) and \textbf{106.7\%} at $D{=}64$ ($40.28$ vs.\ $42.96$\,ms), outperforming SGLang by \textbf{6.5\%--11.8\%} in end-to-end throughput across every tested concurrency ($3{,}955.1$ vs.\ $3{,}709.9$\,tok/s at $D{=}64$) while preserving matched EAGLE acceptance lengths.

\begin{table}[htbp]
  \centering
  \caption{Exact \texttt{GLM-5.3-Flash} (1$\times$SM103) wave latencies and final \texttt{W8} throughput vs.\ frozen SGLang 0.5.23.}
  \label{tab:supp_glm53}
  \footnotesize
  \setlength{\tabcolsep}{5pt}
  \begin{tabular}{@{}lrrr|lrrr@{}}
    \toprule
    \textbf{Wave} & \textbf{$D{=}16$ (ms)} & \textbf{$D{=}64$ (ms)} & \textbf{vs.\ SG} & \textbf{$D$} & \textbf{SG (tok/s)} & \textbf{\texttt{W8} (tok/s)} & \textbf{Gain} \\
    \midrule
    SGLang & 25.90 & 42.96 & 100.0\% & 4 & 695.9 & \textbf{744.6} & \gain{+7.0\%} \\
    \code{W0} & 25.91 & 43.12 & 100.0\% & 8 & 1,046.2 & \textbf{1,113.9} & \gain{+6.5\%} \\
    \code{W4} & 24.64 & 41.50 & 105.1\% & 16 & 1,466.8 & \textbf{1,639.4} & \gain{+11.8\%} \\
    \code{W5c} & 24.35 & 41.33 & 106.4\% & 32 & 2,283.3 & \textbf{2,469.1} & \gain{+8.1\%} \\
    \code{W6} & 24.36 & 40.68 & 106.3\% & 64 & 3,709.9 & \textbf{3,955.1} & \gain{+6.6\%} \\
    \code{W7} & 24.30 & 40.83 & 106.6\% & \multicolumn{4}{c}{\emph{(vs.\ SG column at left: $D{=}16$ step speed)}} \\
    \code{W8} & \textbf{24.06} & \textbf{40.28} & \gain{107.6\%} & \multicolumn{4}{c}{Reverted: \code{W5b} (25.26\,ms), \code{W7v1} (41.15\,ms)} \\
    \bottomrule
  \end{tabular}
\end{table}

\section{Formal Verification (TLA+), Hardware Probes, and Equivalence Gates}
\label{app:formal}

\paragraph{Bounded TLA+ suite and trace replay.}
Rather than relying solely on stress tests, \code{tests/\allowbreak{}framework/\allowbreak{}formal/} models \rsinfer{}'s change protocols in four bounded TLA+ specifications~\cite{lamport2002specifying,gray2006consensus} ($450$ LoC total) checked exhaustively with SHA-256-pinned TLC 1.7.4 (Table~\ref{tab:supp_tla}). Two modeling distinctions proved decisive: (1) decoupling surface \code{Identity} labels from effective runtime state catches false rollbacks (\code{HonestAbort}, \code{ServingMatchesEffect}), and (2) separating heartbeat timeouts (\code{LOST}) from confirmed termination prevents two live processes from writing shared resources (\code{LostIsStopped}). Fifty-nine pytest cases (56 trace-replay tests plus 3 in-memory Python code mutants) parse TLC witness/counterexample JSON traces, verify SHA-256 hashes against \code{.tla} source, step the real Python \code{ProcessHost}, \code{Participant}, \code{Coordinator}, and \code{NodeAgent} handlers event by event, and dynamically strip lifecycle locks or generation filters to verify failure detection. Four subtle early prototype bugs---including a late \code{Pause} re-arming an already-undone \code{Execute} (\code{RearmUndone}) and pre-emptive \code{Abort}s omitting tombstones (\code{ForgetAbort})---were uncovered and permanently locked into \code{Participant.tla}.

\begin{table}[htbp]
  \centering
  \caption{Bounded TLA+ formal verification suite (\texttt{tests/framework/formal/}). Across 43 TLC configs, 12 normal models exhaustively verify $4{,}743$ distinct states with zero violations; 17 targeted bug mutants each violate their exact designated invariant, and 14 reachability witnesses rule out vacuous satisfaction.}
  \label{tab:supp_tla}
  \footnotesize
  \setlength{\tabcolsep}{4pt}
  \resizebox{\textwidth}{!}{%
  \begin{tabular}{l>{\raggedright\arraybackslash}p{5.5cm}>{\raggedright\arraybackslash}p{6.0cm}rr}
    \toprule
    \textbf{TLA+ Spec} & \textbf{Modeled Phenomena \& Scope} & \textbf{Key Verified Safety Invariants} & \textbf{Mutants} & \textbf{Witnesses} \\
    \midrule
    \code{Transaction.tla} & 1 tx, 2 peers, 1 stopped proc; decoupled \code{label} vs.\ \code{effective} state; \code{LOST} vs.\ \code{stopConfirmed}; async loss/replay & \code{DurableBeforeCommit}, \code{CommitBarrier}, \code{StopEvidence}, \code{RollbackPaused}, \code{FailureFreezes}, \code{HonestCommit/Abort} & 6 & 3 \\
    \addlinespace[2pt]
    \code{Participant.tla} & 1 peer, 2 tx IDs; arbitrary duplicate/late/interleaved 2PC RPCs; execute \& undo failures & \code{ClosedNotActive}, \code{ServingMatchesEffect}, \code{CommitHasEffect}, \code{AtMostOnceExecute}, \code{RollbackPaused} & 3 & 5 \\
    \addlinespace[2pt]
    \code{SequentialTransactions.tla} & 2 peers, 2 consecutive txns (Tx1 \code{Execute}$\rightarrow$\code{Abort}, Tx2 \code{Commit}); replayed Tx1 msgs; peer replacement & \code{ReceiptHasEvidence}, \code{NewTransaction\allowbreak{}Preserved}, \code{FailedFirst\allowbreak{}BlocksSecond}, \code{CompletedFirst\allowbreak{}NotReopened} & 4 & 4 \\
    \addlinespace[2pt]
    \code{Incarnation.tla} & 1 \code{ProcId}, 2 incarnations, overlapping async \code{Spawn} across \code{await}; stale \code{Stop}/\code{Exited} & \code{SingleLiveProcess}, \code{NoStaleStop\allowbreak{}KillsSuccessor}, \code{NoStaleReport\allowbreak{}ChangesSuccessor}, \code{GenerationNever\allowbreak{}GoesBack} & 4 & 2 \\
    \midrule
    \textbf{Total (450 LoC)} & \textbf{12 normal configs ($4{,}743$ states)} & \textbf{+ 59 Python trace-replay \& memory-mutant tests} & \textbf{17} & \textbf{14} \\
    \bottomrule
  \end{tabular}%
  }
\end{table}

\paragraph{All 17 TLA+ protocol bug mutants.}
In \code{tests/framework/formal/run.py}, every bug mutant must fail with a counterexample violating its exact target safety invariant:
{\raggedright
\begin{itemize}[itemsep=2pt,topsep=2pt]
  \item \textbf{\code{Transaction.tla} (6):} \code{EarlyResume} $\rightarrow$ \code{CommitBarrier}; \code{LostIsStopped} $\rightarrow$ \code{StopEvidence}; \code{SwallowRollback} $\rightarrow$ \code{RollbackPaused}; \code{NoFreeze} $\rightarrow$ \code{FailureFreezes}; \code{VolatileDecision} $\rightarrow$ \code{DurableBeforeCommit}; \code{UnilateralRollback} $\rightarrow$ \code{CommitCompatible}.
  \item \textbf{\code{Participant.tla} (3):} \code{ForgetAbort} $\rightarrow$ \code{ClosedNotActive}; \code{RearmUndone} $\rightarrow$ \code{AtMostOnceExecute}; \code{ResumeFailedUndo} $\rightarrow$ \code{RollbackPaused}.
  \item \textbf{\code{SequentialTransactions.tla} (4):} \code{OldAbortTouchesNew} $\rightarrow$ \code{NewTransactionPreserved}; \code{OldReceiptCountsForNew} $\rightarrow$ \code{ReceiptHasEvidence}; \code{IgnoreRecovery} $\rightarrow$ \code{FailedFirstBlocksSecond}; \code{RouteAcrossIncarnation} $\rightarrow$ \code{CompletedFirstNotReopened}.
  \item \textbf{\code{Incarnation.tla} (4):} \code{NoLifecycleLock} $\rightarrow$ \code{SingleLiveProcess}; \code{IgnoreStopGeneration} $\rightarrow$ \code{NoStaleStopKillsSuccessor}; \code{AcceptStaleReport} $\rightarrow$ \code{NoStaleReportChangesSuccessor}; \code{AllowOlderSpawn} $\rightarrow$ \code{GenerationNeverGoesBack}.
\end{itemize}
}

\paragraph{Explicit scope boundaries.}
Setting \code{CHECK\_DEADLOCK FALSE} verifies safety rather than liveness; two-peer models do not inductively prove $N$-peer liveness; coordinator crash recovery from corrupted SQLite media is unmodeled; and \code{RouteAcrossIncarnation} documents that endpoint isolation relies on fresh per-incarnation transport bindings rather than wire-payload incarnation tags.

\paragraph{SM100 hardware probes, A/B/C defect planting, and equivalence gates.}
Before migrating full models, 11 hardware probes on 8$\times$SM100 GPUs exposed three CUDA realities: (1) unloading a kernel or freeing tensors before destroying captured \code{CUDAGraph}s raises zero CUDA errors while silently replaying stale code or garbage HBM; (2) each cuBLAS stream caches an ${\sim}8$\,MiB workspace (up to ${\sim}270$\,MiB across PyTorch's 32-stream pool), calling \code{\_cuda\_clearCublasWorkspaces()} silently corrupts sibling-stream graphs ($76.2\%$ logit mismatch), and entering \code{torch.cuda.graph} under fragmentation triggers \code{empty\_cache()} stalls up to $5.7$\,s---motivating a single capture stream and shared graph pool; and (3) A/B/C adversarial defect planting~\cite{deng2026infradev} validates guards against sabotaged mutants $C$, including \code{C\_eager} ($+2/{-}1$ LoC, capturing graphs but running eager Python, caught by replay spies), \code{C\_catalog} ($-2$ LoC, omitting \code{Catalog.version}, caught before buffer mutation), and three planted prefix-cache bugs (evicting locked Radix nodes, overwriting shared 16-layer KV pages, and 1-token GDN conv checkpoint shift raising state error from $0.85\%$ to $57\%$). For low-precision MoE models where standard GPU \code{F.linear} and \code{mean(-1)} alter $85\%$ of FP32 LSBs across batch sizes and flip top-6 of 384 expert routing within 8 layers, \rsinfer{} pairs batch-invariant reference kernels~\cite{he2025nondeterminism} and bit-exact \code{TileLang}~\cite{wang2025tilelang} backends across five equivalence gates: (1) batched vs.\ single-request, (2) CUDA Graph vs.\ eager, (3) 1-step overlap vs.\ synchronous, (4) prefix-cache hit vs.\ cold prefill, and (5) multi-rank \code{DP4+EP4} with online EPLB moves vs.\ single-rank.

\section{Extended Evaluation Data}
\label{app:extended_eval}

\paragraph{Complete 20-scenario 1-GPU update-latency matrix.}
Table~\ref{tab:supp_20scenarios} reports all 20 code, configuration, and weight-update scenarios summarized by the five representative classes in Figure~\ref{fig:eval_overhead}a (5-trial medians on 1$\times$SM100 \code{Qwen3.8}, warm OS page cache, CUDA graphs disabled across all three systems to isolate warm-restart vs.\ live-update latency; full graph-recapture timings are reported on 4-GPU \code{DS4.1} at $5.18$\,s for 16 buckets, 4-GPU \code{MiMo2.6} at $1.5$--$2.4$\,s for non-graph waves, and 1-GPU \code{GLM-5.3-Flash} at $12$--$20$\,s for 7 buckets). Across the 17 \code{r1}--\code{r3} code and configuration scenarios (\code{A1}--\code{A8c}, \code{B1}--\code{B7}), \rsinfer{} commits in $1.00$--$2.22$\,s---$32.2\times$--$71.7\times$ ($32\times$--$72\times$) faster than SGLang and $44.3\times$--$98.8\times$ ($44\times$--$99\times$) faster than vLLM---with 300/300 bit-exact post-update verification checks. Pool-parameter configs (\code{B5}--\code{B7}: \code{holder.mem\_fraction}, \code{state.kv.page\_size}, \code{state.gdn.ssm\_dtype}) are \code{startup}-bound keys that rebuild drained/empty KV and GDN pools in place at \code{r2} ($1.02$--$1.15$\,s) while keeping the $55.6$\,GiB BF16 weights pinned in HBM (\code{core.state.weights}); editing the weight loader itself (\code{A9}) triggers \code{r4} ($27.56$\,s) to reload weights from warm OS page cache. Between performance sweeps, evaluation harnesses flush prefix caches and run fixed warmup steps before steady-state timing so candidate comparisons do not inherit stale cache state.

\begin{table}[htbp]
  \centering
  \caption{Complete 20-scenario 1-GPU (\texttt{Qwen3.8}, SM100) live-update latency matrix (5-trial medians in seconds). All three systems run with warm OS page caches and CUDA graphs disabled to give SGLang 0.5.23 and vLLM 0.26.0 their fastest warm restart.}
  \label{tab:supp_20scenarios}
  \footnotesize
  \setlength{\tabcolsep}{5pt}
  \begin{tabular}{@{}llrrrrrr@{}}
    \toprule
    \textbf{ID} & \textbf{Scenario} & \textbf{Rung} & \textbf{\rsinfer{} (s)} & \textbf{SGLang (s)} & \textbf{vLLM (s)} & \textbf{vs.\ SGLang} & \textbf{vs.\ vLLM} \\
    \midrule
    \code{A1}  & FCFS policy edit & \code{r2} & 1.41 & 67.40 & 96.85 & $47.8\times$ & $68.7\times$ \\
    \code{A2}  & Scheduler loop edit & \code{r2} & 1.53 & 70.89 & 96.29 & $46.3\times$ & $62.9\times$ \\
    \code{A3}  & Sampler logic edit & \code{r2} & 1.51 & 71.71 & 96.12 & $47.5\times$ & $63.7\times$ \\
    \code{A4}  & Norm kernel edit & \code{r3} & 1.53 & 69.64 & 99.38 & $45.5\times$ & $65.0\times$ \\
    \code{A5}  & Attention layer edit & \code{r3} & 1.54 & 72.22 & 96.95 & $46.9\times$ & $63.0\times$ \\
    \code{A6}  & GDN attention kernel edit & \code{r3} & 1.52 & 70.84 & 97.49 & $46.6\times$ & $64.1\times$ \\
    \code{A7}  & Model forward wiring edit & \code{r3} & 1.53 & 69.74 & 103.82 & $45.6\times$ & $67.9\times$ \\
    \code{A8a} & Tokenizer reload & \code{r2} & 2.22 & 71.48 & 98.37 & $32.2\times$ & $44.3\times$ \\
    \code{A8b} & Detokenizer reload & \code{r2} & 1.67 & 69.68 & 95.59 & $41.7\times$ & $57.2\times$ \\
    \code{A8c} & HTTP frontend reload & \code{r2} & 1.77 & 71.88 & 99.20 & $40.6\times$ & $56.0\times$ \\
    \code{B1}  & Overlap toggle (live) & \code{r1} & \textbf{1.00} & 71.73 & 98.78 & \gain{71.7$\times$} & \gain{98.8$\times$} \\
    \code{B2}  & Max concurrency config & \code{r1} & 1.03 & 71.21 & 97.85 & $69.1\times$ & $95.0\times$ \\
    \code{B3}  & Prefill chunk size config & \code{r1} & 1.02 & 65.44 & 96.64 & $64.2\times$ & $94.7\times$ \\
    \code{B4}  & Max context config & \code{r2} & 1.04 & 71.04 & 93.39 & $68.3\times$ & $89.8\times$ \\
    \code{B5}  & Memory fraction config & \code{r2} & 1.02 & 68.58 & 98.22 & $67.2\times$ & $96.3\times$ \\
    \code{B6}  & KV page size config & \code{r2} & 1.02 & 64.47 & 95.72 & $63.2\times$ & $93.8\times$ \\
    \code{B7}  & GDN state dtype config & \code{r2} & 1.15 & 67.04 & 94.51 & $58.3\times$ & $82.2\times$ \\
    \midrule
    \code{A9}  & Weight loader edit & \code{r4} & 27.56 & 71.23 & 97.35 & $2.6\times$ & $3.5\times$ \\
    \code{C1}  & Disk weight swap (55.6\,GiB) & \code{r4} & 26.62 & 24.83 & 26.02 & $0.9\times$ & $1.0\times$ \\
    \code{A10} & Framework-core restart & \code{r6} & 37.58 & 68.43 & 98.73 & $1.8\times$ & $2.6\times$ \\
    \bottomrule
  \end{tabular}
\end{table}

\paragraph{Extended 64K-context and 256-batch \code{Qwen3.8} SM100 workloads.}
Table~\ref{tab:supp_qwen_ext} details representative points from the 25-workload long-context (\code{max\_context=65,536}) and aligned large-batch (\code{max\_rows=256}, SGLang radix cache disabled to lift its 60-request Mamba slot cap) evaluations on 1$\times$SM100. We report both \rsinfer{}'s \emph{Default} chunked-prefill mode and an experimental \emph{Eager Prefill} mode (eager FlashInfer prefill dispatch without prefill-stage graph/chunk overhead), which boosts 8K--32K long-prefill throughput by $+4.87\%$--$+6.15\%$ over SGLang while hitting a client HTTP read timeout/error ($\times$ read err) at maximum concurrency $C{=}256$, where \emph{Default} completes cleanly at $9{,}779.0$\,tok/s ($+5.02\%$).

\begin{table}[htbp]
  \centering
  \caption{Extended \texttt{Qwen3.8} SM100 workloads (\texttt{token\_budget=16,384}). Prefill rows report input \texttt{tok/s}; decode, long-output, and large-batch rows report output \texttt{tok/s}.}
  \label{tab:supp_qwen_ext}
  \footnotesize
  \setlength{\tabcolsep}{5pt}
  \begin{tabular}{llrrrrr}
    \toprule
    \textbf{Workload Family} & \textbf{Setting ($\text{in}\rightarrow\text{out}$, Conc.)} & \textbf{Default} & \textbf{Eager Prefill} & \textbf{SGLang} & \textbf{Default Gain} & \textbf{Eager Gain} \\
    \midrule
    Long Prefill & $8{,}192 \rightarrow 32$, $C{=}16$ & 19,692.4 & \textbf{20,703.4} & 19,504.8 & $+0.96\%$ & \gain{+6.15\%} \\
    Long Prefill & $16{,}384 \rightarrow 32$, $C{=}4$ & 17,123.1 & \textbf{17,938.3} & 17,004.5 & $+0.70\%$ & \gain{+5.49\%} \\
    Long Prefill & $32{,}768 \rightarrow 32$, $C{=}16$ & 15,743.7 & \textbf{16,448.3} & 15,684.4 & $+0.38\%$ & \gain{+4.87\%} \\
    Context Decode & $8{,}192 \rightarrow 512$, $C{=}16$ & 660.1 & \textbf{677.8} & 640.5 & $+3.06\%$ & \gain{+5.82\%} \\
    Context Decode & $16{,}384 \rightarrow 512$, $C{=}16$ & 397.2 & \textbf{409.8} & 389.2 & $+2.05\%$ & \gain{+5.27\%} \\
    Long Output & $512 \rightarrow 4{,}096$, $C{=}16$ & \textbf{1,435.6} & 1,435.0 & 1,346.2 & \gain{+6.65\%} & \gain{+6.60\%} \\
    Long Output & $512 \rightarrow 8{,}192$, $C{=}16$ & 1,401.1 & \textbf{1,401.5} & 1,312.9 & \gain{+6.72\%} & \gain{+6.75\%} \\
    Long Output & $512 \rightarrow 16{,}384$, $C{=}16$ & \textbf{1,331.0} & 1,330.4 & 1,243.7 & \gain{+7.02\%} & \gain{+6.97\%} \\
    Aligned Large Batch & $128 \rightarrow 1{,}024$, $C{=}64$ & 4,034.6 & \textbf{4,062.3} & 3,941.9 & $+2.35\%$ & \gain{+3.05\%} \\
    Aligned Large Batch & $128 \rightarrow 1{,}024$, $C{=}128$ & 6,718.6 & \textbf{6,753.3} & 6,204.6 & \gain{+8.28\%} & \gain{+8.84\%} \\
    Aligned Large Batch & $128 \rightarrow 1{,}024$, $C{=}256$ & \textbf{9,779.0} & $\times$ (read err) & 9,311.5 & \gain{+5.02\%} & --- \\
    \bottomrule
  \end{tabular}
\end{table}

\paragraph{Extended \code{DS4.1} 131K YoCo decode sweep and AgentX latency percentiles.}
Table~\ref{tab:supp_ds41_ext} provides two complementary \code{DS4.1} datasets omitted from Figure~\ref{fig:eval_ds1017} for space: (top) the full 7-point 131K steady-state YoCo decode sweep across $D{=}4$--$256$ sequences/GPU (where \rsinfer{} beats both stock DeepInfer and local-Engram \code{DI+} at every point, by $+2.9\%$--$+11.5\%$ in per-user decode speed and total GPU throughput), and (bottom) complete P50, P90, and P99 TTFT and TPOT percentiles on the 131K AgentX validation split ($C{=}16, 24, 48$).

\begin{table}[htbp]
  \centering
  \caption{Extended 4-GPU (\texttt{DP4+EP4}) \texttt{DS4.1} evaluation. Top: 131K steady-state YoCo decode sweep across $D{=}4$--$256$ sequences/GPU. Bottom: complete P50/P90/P99 TTFT and TPOT percentiles on the held-out AgentX 131K validation split (328 requests).}
  \label{tab:supp_ds41_ext}
  \footnotesize
  \setlength{\tabcolsep}{5pt}
  \resizebox{\textwidth}{!}{%
  \begin{tabular}{@{}lrrrrrrr@{}}
    \toprule
    \multicolumn{8}{@{}l}{\textbf{(a) 131K Steady-State YoCo Decode Sweep (per-user tok/s/u $\mid$ per-GPU k\,tok/s)}} \\
    \midrule
    \textbf{Batch $D$/GPU} & \textbf{\rsinfer{} (u)} & \textbf{\texttt{DI+} (u)} & \textbf{DeepInfer (u)} & \textbf{\rsinfer{} (k/GPU)} & \textbf{\texttt{DI+} (k/GPU)} & \textbf{DeepInfer (k/GPU)} & \textbf{Gain vs.\ DI} \\
    \midrule
    $D{=}4$   & \textbf{117.87} & 105.73 & 105.75 & \textbf{0.471} & 0.423 & 0.423 & \gain{+11.5\%} \\
    $D{=}8$   & \textbf{94.04}  & 85.36  & 86.23  & \textbf{0.752} & 0.683 & 0.690 & \gain{+9.1\%} \\
    $D{=}16$  & \textbf{75.93}  & 69.11  & 70.44  & \textbf{1.215} & 1.106 & 1.127 & \gain{+7.8\%} \\
    $D{=}32$  & \textbf{60.38}  & 56.90  & 56.48  & \textbf{1.932} & 1.821 & 1.807 & \gain{+6.9\%} \\
    $D{=}64$  & \textbf{54.05}  & 51.46  & 51.72  & \textbf{3.459} & 3.293 & 3.310 & \gain{+4.5\%} \\
    $D{=}128$ & \textbf{51.51}  & 49.20  & 49.23  & \textbf{6.593} & 6.298 & 6.301 & \gain{+4.6\%} \\
    $D{=}256$ & \textbf{45.39}  & 43.75  & 44.10  & \textbf{11.621} & 11.199 & 11.290 & \gain{+2.9\%} \\
    \midrule
    \multicolumn{8}{@{}l}{\textbf{(b) AgentX 131K Validation Latency Percentiles (TTFT in seconds; TPOT in milliseconds)}} \\
    \midrule
    \textbf{Concurrency} & \textbf{Metric} & \textbf{DI P50} & \textbf{\rsinfer{} P50} & \textbf{DI P90} & \textbf{\rsinfer{} P90} & \textbf{DI P99} & \textbf{\rsinfer{} P99} \\
    \midrule
    $C{=}16$ & TTFT (s)  & 1.77 & \textbf{0.76} ($2.33\times$) & 4.21 & \textbf{2.28} ($1.85\times$) & 7.48  & \textbf{3.88} ($1.93\times$) \\
    $C{=}24$ & TTFT (s)  & 1.89 & \textbf{0.74} ($2.55\times$) & 5.17 & \textbf{2.26} ($2.29\times$) & 11.50 & \textbf{4.24} ($2.71\times$) \\
    $C{=}48$ & TTFT (s)  & 1.72 & \textbf{0.67} ($2.57\times$) & 7.00 & \textbf{3.19} ($2.19\times$) & 13.40 & \textbf{7.73} ($1.73\times$) \\
    \addlinespace[2pt]
    $C{=}16$ & TPOT (ms) & 10.36 & \textbf{8.86} ($1.17\times$) & 12.47 & \textbf{10.42} ($1.20\times$) & 23.32  & \textbf{13.20} ($1.77\times$) \\
    $C{=}24$ & TPOT (ms) & 11.28 & \textbf{9.41} ($1.20\times$) & 14.01 & \textbf{11.90} ($1.18\times$) & 91.96  & \textbf{33.72} ($2.73\times$) \\
    $C{=}48$ & TPOT (ms) & 11.76 & \textbf{10.10} ($1.16\times$) & 24.81 & \textbf{17.61} ($1.41\times$) & 358.41 & \textbf{303.90} ($1.18\times$) \\
    \bottomrule
  \end{tabular}%
  }
\end{table}

\clearpage
\bibliographystyle{plainnat}
\bibliography{refs}

\end{document}